\documentclass[aps,pre,preprint,groupedaddress,amssymb]{revtex4-2}
\usepackage{graphicx}
\usepackage{dcolumn}
\usepackage{bm}
\usepackage{amsmath}
\usepackage{epsfig}
\usepackage{color,hyperref}
\usepackage{amssymb,dsfont}

\usepackage{appendix}

\begin{document}

\title{Occupation time statistics and weak ergodicity breaking of geometric Brownian motion}
\author{Vicen\c c M\'endez}
\email{vicenc.mendez@uab.cat}
\author{Rosa Flaquer-Galm\'es}
\author{Javier Crist\'in}

\affiliation{Grup de F\'{\i}sica Estad\'{\i}stica, Departament de F\'{\i}sica. Facultat de Ci\`{e}ncies, Universitat Aut\`{o}noma de Barcelona, 08193 Barcelona, Spain}

\begin{abstract}
We study the occupation-time statistics and ergodic properties of geometric
Brownian motion. Solving the Feynman--Kac equation we obtain the first two moments and the probability density function of the time spent inside an interval $[a,b]$
($T_{ab}$) and below a threshold $a$ ($T_a$) for arbitrary initial position
$x_0$. From them we
derive the ergodicity breaking parameter as a
function of the noise strength $\sigma$, the drift $\mu$ and $x_0$. For $\sigma^2<2\mu$, both $T_{ab}$ and $T_a$ converge to finite random variables with stationary distributions, whereas for $\sigma^2>2\mu$, $T_a$ saturates to $t$ and therefore is ergodic, while $T_{ab}$ remains a random variable. At $\sigma^2=2\mu$, the geometric Brownian motion is recurrent and behaves like a Brownian motion. We further show that these results are particular cases of time averages of arbitrary observables, whose universality classes are set by their integrability with
respect to the infinite invariant density $1/x$ of geometric Brownian motion. For $\sigma^2\neq2\mu$, when the motion is not recurrent, the long time behavior of the time-averaged observables is fixed by their integrability near the boundary towards which trajectories are attracted. We test our results with Monte Carlo simulations showing an excellent agreement.
\end{abstract}

\maketitle

\section{Introduction}

Geometric Brownian motion (GBM) is a prototypical non-stationary stochastic process featuring multiplicative noise that is directly proportional to the state of the system, therefore it has been used extensively to model phenomena where growth or decay rates fluctuate randomly. The most prominent application of GBM is in  quantitative finance to model stock prices \cite{BlackScholes73} or income and wealth distributions \cite{Bouchaud00}. Moreover, it has found multiple applications in fields as diverse as population dynamics \cite{May73}, active matter \cite{Marchetti13}, or disordered physical systems \cite{BouchaudGeorges90}. 

\begin{figure}
    \centering
    \includegraphics[width=\textwidth]{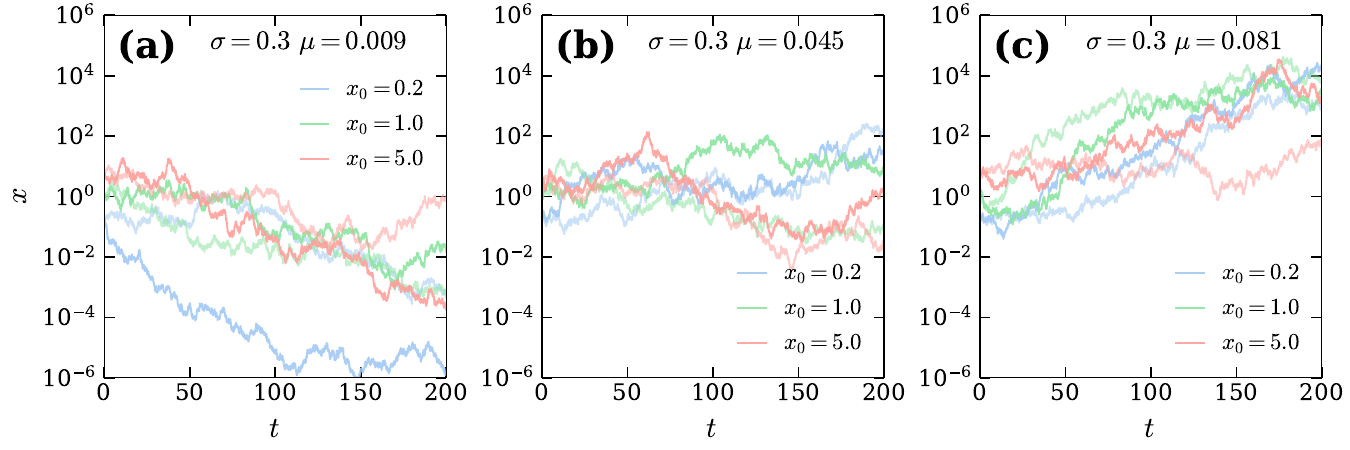}
  \caption{Sample trajectories of GBM for (a) $\mu=0.009$, (b) $\mu=0.045$, and (c) $\mu=0.081$, with $\sigma=0.3$ and initial positions $x_0=0.2$, $x_0=1.0$, and $x_0=5.0$; two realizations per initial condition. For the parameters in panel (a), $\sigma^2>2\mu$, trajectories are transient towards $x=0$. In panel (b), corresponding to the critical case $\sigma^2=2\mu$, GBM behaves as a standard Brownian motion in logarithmic coordinates. In panel (c), where $\sigma^2<2\mu$, trajectories are transient towards $x\to\infty$ and exhibit unbounded growth.}
    \label{fig4}
\end{figure}

The temporal evolution of a trajectory of a random walker $x(t)$ from $\tau=0$ to $\tau=t$ which follows a GBM is governed by the Langevin equation

\begin{eqnarray}
    \frac{dx}{dt}=\mu x+x\xi(t),
    \label{le}
\end{eqnarray}
where $\xi(t)$ is zero-mean Gaussian white noise with autocorrelation $\left\langle \xi(t)\xi(t')\right\rangle =\sigma^{2}\delta(t-t')$, $\sigma$ denotes the noise intensity, and $\mu$ represents the deterministic drift parameter. Adopting the Itô stochastic calculus interpretation, integration of Eq.~\eqref{le} yields the explicit trajectory
\begin{eqnarray}
x(t)=x_{0}e^{\left(\mu-\frac{\sigma^{2}}{2}\right)t}e^{\sigma W(t)},
    \label{xt}
\end{eqnarray}
where $x_0=x(t=0)$ and $W(t)$ is the standard Wiener process satisfying $\left\langle W(t)W(t')\right\rangle =\min(t,t')$. Equation~\eqref{xt} highlights the decisive role played by the effective drift coefficient $\mu - \sigma^2/2$. When $\sigma^2>2\mu$, the deterministic factor decays exponentially, driving $x(t) \to 0$ as $t \to \infty$. Conversely, when $\sigma^2<2\mu$, trajectories grow exponentially fast in time and $x(t) \to \infty$ as $t \to \infty$. The boundary case $\sigma^2=2\mu$ marks a critical driftless transition point where $x(t)$ exhibits logarithmic diffusion. In Fig.~\ref{fig4} we show sample trajectories of the GBM for the three different regimes to illustrate these points. In particular, in panel a) we can see how trajectories decay to $0$ while in panel c) they grow to infinity.

Many quantities of interest in applications of GBM, however, depend on the whole trajectory rather than on the value of $x(t)$ at a given time. They take the form of functionals $\int_0^t f(x(t'))\,dt'$, such as the time a price spends inside a corridor~\cite{Linetsky1999,Fusai2000}, the time a population spends above an extinction threshold, or a household spends within an income bracket. Divided by $t$, these functionals are time averages, so their statistics determine the ergodic properties of GBM~\cite{Majumdar05,Grebenkov07}.

One-time probability density functions (PDFs) of GBM are well established, and their asymptotic behavior has been analyzed in detail for generalizations of the GBM \cite{Giordano2023}. Still, the PDF is an ensemble property and does not capture how individual trajectories behave. Path-dependent functionals, such as residence or occupation times, provide far richer insights into non-equilibrium dynamics, trajectory heterogeneity, and ergodicity \cite{Kac49,Majumdar05,Grebenkov07}. For Brownian motion (BM), occupation statistics are dictated by classical limit theorems, such as the celebrated Lévy arcsine laws \cite{Levy39,Kac51}. However, how multiplicative noise, spatial domain boundaries, and persistent memory of initial conditions ($x_0$) modify occupation statistics, stationarity, and weak ergodicity breaking (WEB) in GBM remains an active open question.
Because $\ln x(t)$ performs a BM with constant drift, the
occupation times of GBM are closely related to classical results on
occupation times of drifted BM. The total time spent above a
level by a BM with negative drift is known~\cite{Imhof1986,DoneyGrey1989}, and
finite-time distributions of half occupation times and occupation times in bands have
been derived in mathematical finance, where they determine the price of
occupation-time derivatives such as step, corridor and $\alpha$-quantile
options~\cite{Akahori1995,Dassios1995,Takacs1996,Pechtl1999,Linetsky1999,Hugonnier1999,Fusai2000,BorodinSalminen2002}.
Ergodicity breaking in GBM has been discussed
mainly for the growth rate and the moments of
$x(t)$~\cite{PetersKlein2013,Peters2019,Stojkoski2021} and for the
time-averaged mean-squared
displacement~\cite{Cherstvy2021,Vinod2022}, while the infinite invariant
density of GBM was identified in Ref.~\cite{Giordano2023} through ensemble
averages.

In this work we study the statistical properties of time averages of integrable
observables with respect to the infinite invariant density. We
use occupation times as a guiding example and quantify the
heterogeneity among trajectories through the ergodicity breaking (EB) parameter across all drift regimes ($\sigma^2 > 2\mu$, $\sigma^2 = 2\mu$, and $\sigma^2 < 2\mu$). 

This article is organized as follows. In Sec.~\ref{sec:WEB}, we
review the statistical framework of weak ergodicity breaking. In Sec.~\ref{sec:interval}, we solve the Feynman--Kac
equation for the occupation time $T_{ab}$ in a finite interval $[a,b]$,
analyzing its moments, ergodic properties, and probability distributions.
In Sec.~\ref{sec:threshold}, we extend our analysis to threshold occupation times $T_a$ and
characterize the transition in its ergodic properties. In Sec.~\ref{sec:general}, we show
that these results are derived from general properties of time
averages of arbitrary observables, which we classify according to their
integrability with respect to the infinite invariant density of GBM.
Sec.~\ref{sec:discussion} offers a detailed physical discussion and interdisciplinary
implications. Finally, Sec.~\ref{sec:conclusions} summarizes our main conclusions.

\section{Weak ergodicity breaking}
\label{sec:WEB}
The ergodic properties of observables of random walks have attracted much interest in recent years \cite{WeBa09,He08,Th14,Me15,Bu10}. One of the main ways these properties are characterized is through the parameter known as the ergodicity breaking parameter (EB), which is a measure of the heterogeneity among different trajectories of one ensemble. By definition, it is zero when the observable is ergodic and non-zero when it is non-ergodic. If the mean value of the observable can be linked to the moments of a stochastic functional then the EB can be expressed in terms of the first two moments of the functional as we show below.

Let us consider a stochastic trajectory $x(\tau)$ observed from $\tau=0$ up to the measurement time $\tau = t$. Consider an observable $\mathcal{O}[x(\tau)]$, a function of the trajectory $x(\tau)$. Since $x(\tau)$ is stochastic in nature, the observable $\mathcal{O}[x(\tau)]$ will also be fluctuating between the realizations. An observable of the random walk is said to be ergodic if the ensemble average equals the time average $\left\langle \mathcal{O}\right\rangle =\ensuremath{\overline{\mathcal{O}}}$ in the long time limit. This means that if $\mathcal{O}[x(\tau)]$ is ergodic, then its time average $\ensuremath{\overline{\mathcal{O}}}$ is not a random variable. As a consequence, the limiting PDF of $\ensuremath{\overline{\mathcal{O}}}$ is a Dirac delta function:
\begin{eqnarray}
P(\overline{\mathcal{O}},t)\underset{t\to\infty}{\approx}\delta\left(\overline{\mathcal{O}}-\left\langle \mathcal{\overline{O}}\right\rangle \right),
     \label{lpdf}
 \end{eqnarray} 
if $\lim_{t\to \infty} \left\langle \mathcal{\overline{O}}\right\rangle \neq 0$.
Recall that the probability density $P(x,t|x_0)$ is the probability to find the walker at point $x$ at time $t$ if it was initially at $x_0$.
 If the observable is integrable with respect to the density $P(x,t|x_0)$, then the ensemble average is given by
\begin{equation}
    \left\langle \mathcal{O}[x(t)]\right\rangle =\int_{-\infty}^{\infty}\mathcal{O}[x]P(x,t|x_0)dx.
    \label{meno}
\end{equation}
The time average of $\mathcal{O}[x(t)]$ is defined as
\begin{equation}
    \ensuremath{\overline{\mathcal{O}[x(t)]}}=\frac{1}{t}\int_{0}^{t}\mathcal{O}[x(\tau)]d\tau.
    \label{tav}
\end{equation}
For non-ergodic observables, since $\overline{\mathcal{O}}$ fluctuates, its variance $\textrm{Var}(\overline{\mathcal{O}})$ is non-zero in the long time limit. Otherwise, for an ergodic observable $\textrm{Var}(\overline{\mathcal{O}})=0$ in the long time limit. Keeping this in mind, the ergodicity breaking parameter EB is defined as
\begin{eqnarray}
\textrm{EB}=\lim_{t\to\infty}\frac{\textrm{Var}(\overline{\mathcal{O}})}{\left\langle \overline{\mathcal{O}}\right\rangle ^{2}}=\lim_{t\to\infty}\frac{\left\langle \overline{\mathcal{O}}^{2}\right\rangle -\left\langle \overline{\mathcal{O}}\right\rangle ^{2}}{\left\langle \overline{\mathcal{O}}\right\rangle ^{2}}.
  \label{EB}
\end{eqnarray}
For ergodic observables, one should have $\textrm{EB}= 0$. 
The time integral up to the measurement time $t$ of an observable of the trajectory defines a stochastic functional
\begin{eqnarray}
 Z(t)=\int_{0}^{t}\mathcal{O}[x(\tau)]d\tau   
 \label{Z}
\end{eqnarray}
and so from \eqref{tav}, $Z(t)=t\ensuremath{\overline{\mathcal{O}[x(t)]}}$ and
\begin{eqnarray}
 \ensuremath{\left\langle \overline{\mathcal{O}}\right\rangle =}\frac{\left\langle Z(t)\right\rangle }{t},\quad\ensuremath{\left\langle \overline{\mathcal{O}}^{2}\right\rangle =}\frac{\left\langle Z(t)^{2}\right\rangle }{t^{2}}.   
 \label{o}
\end{eqnarray}
Finally, from \eqref{EB} we can find the EB in terms of the first two moments of the functional
\begin{eqnarray}
\textrm{EB}=\lim_{t\to\infty}\frac{\left\langle Z(t)^{2}\right\rangle }{\left\langle Z(t)\right\rangle ^{2}}-1.
    \label{EB2}
\end{eqnarray}
Note that EB measures the relative fluctuations of the time average and
remains well defined, and possibly non-zero, even when $\langle\overline{\mathcal{O}}\rangle$
vanishes at long times; we use it as the operational criterion for ergodicity
throughout.

The moments of the functional $Z(t)$ defined by Eq.~\eqref{Z} can be obtained from the characteristic function. Let $P(Z,t|x_0)$ be the one-time PDF of $Z(t|x_0)$ and $Q(p,t|x_0)$ its characteristic function (or moment-generating function), which is nothing but its Laplace transform with respect to $Z$, that is, 
\begin{eqnarray}
    Q(p,t|x_0)&\equiv&\mathcal{L}_{Z\to p}[P(Z,t|x_0)]=\int_{0}^{\infty}e^{-pZ}P(Z,t|x_0)dZ\nonumber\\
    &=&\left\langle e^{-pZ(t|x_0)}\right\rangle .
    \label{mgf0}
\end{eqnarray}
Expanding the exponential in power series we write
\begin{equation}
    Q(p,t|x_0)=\left\langle \sum_{n=0}^{\infty}\frac{(-p)^{n}}{n!}Z(t|x_0)^{n}\right\rangle =\sum_{n=0}^{\infty}\frac{(-p)^{n}}{n!}\left\langle Z(t|x_0)^{n}\right\rangle .
    \label{mgf}
\end{equation}
We also introduce another Laplace transform conjugate to time as
\begin{eqnarray}
  \tilde{Q}(p,s|x_0)=\mathcal{L}_{t\to s}[Q(p,t|x_0)]
  =\int_0 ^\infty dt~ e^{-st}Q(p,t|x_0).
  \label{Qps}
\end{eqnarray}
The moments of $Z(t|x_0)$ can be obtained from the derivatives of $\tilde{Q}(p,s|x_0)$ in a systematic manner. To do this, we first define the Laplace transform of the moments 
\begin{eqnarray}
       \left\langle Z(s|x_{0})^{n}\right\rangle &\equiv&\mathcal{L}_{t\to s}[\left\langle Z(t|x_{0})^{n}\right\rangle ] \nonumber \\
   & = &\int_0^\infty dt ~e^{-st} \int_{0}^{\infty}Z(t|x_0)^{n}P(Z,t|x_{0})dZ. 
\end{eqnarray}
By noting the steps below
\begin{eqnarray}
    \left\langle Z(s|x_{0})^{n}\right\rangle = 
    \int_0^\infty dt ~e^{-st} \int_{0}^{\infty} \left[(-1)^n \frac{\partial^n}{\partial p^n} e^{-pZ} \right]_{p=0}
    P(Z,t|x_{0})dZ,
\end{eqnarray}
it is then straightforward to show that the moments are represented in terms of the generating function in the following way
\begin{align}
    \left\langle Z(s|x_0)^{n}\right\rangle =(-1)^{n} \frac{\partial^{n}\tilde{Q}(p,s|x_0)}{\partial p^{n}}\bigg|_{p=0}. 
    \label{moments}
\end{align}
The generating function $Q(p,t|x_0)$ satisfies a backward master equation known as the Feynman--Kac equation \cite{Kac49,Kac51}. If $x(t)$ follows the Langevin equation \eqref{le} then the Feynman--Kac equation for $Q(p,t|x_0)$ \cite{De18} is
\begin{eqnarray}
\frac{\partial Q(p,t|x_{0})}{\partial t}=\frac{\sigma^{2}x_{0}^{2}}{2}\frac{\partial^{2}Q(p,t|x_{0})}{\partial x_{0}^{2}}+\mu x_{0}\frac{\partial Q(p,t|x_{0})}{\partial x_{0}}-p\mathcal{O}[x_{0}]Q(p,t|x_{0}),
\label{FK0}
\end{eqnarray}
which has to be solved under the appropriate boundary conditions and the initial condition $Q(p,t=0|x_0)=1$. 

\section{Occupation time in an interval}
\label{sec:interval}
We want to study here the statistical properties of the occupation time of a GBM in the interval $[a,b]$ (with $b>a>0$), say $T_{ab}(t)$ during the time interval $[0,t]$:
\begin{eqnarray}
 T_{ab}(t)=\int_0^t \mathds{1}_{[a,b]}(x(\tau))d\tau,
\label{eq:Tab}
\end{eqnarray}
where $\mathds{1}_{[a,b]}(x)$ is the indicator function: it is 1 if $x\in[a,b]$ and 0 otherwise. To solve the corresponding Feynman--Kac equation for this observable, we need to write Eq.~\eqref{FK0} in terms of the indicator function, as we detail in Appendix~\ref{app:deriv_Q}, in Laplace space for both the observable $T_{ab} \to p$ and time $t \to s$, which yields 

\begin{eqnarray}
\tilde{Q}(p,s|x_{0})=\left\{ \begin{array}{cc}
\frac{1}{s}\left[1+\frac{p}{s+p}\frac{F_{1}(s,p)}{G(s,p)}x_{0}^{m_{+}(s)}\right], & x_{0}\in(0,a]\\
\frac{1}{s+p}\left[1+\frac{p}{s}\frac{F_{2}(s,p)x_{0}^{m_{+}(s+p)}+F_{3}(s,p)x_{0}^{m_{-}(s+p)}}{G(s,p)}\right], & x_{0}\in[a,b]\\
\frac{1}{s}\left[1+\frac{p}{s+p}\frac{F_{4}(s,p)}{G(s,p)}x_{0}^{m_{-}(s)}\right], & x_{0}\in[b,+\infty)
\end{array}\right.
\label{Q}
\end{eqnarray}

where $m_i(s)$, $F_i(s,p)$ and $G(s,p)$ are functions of the model parameters, $\mu$ and $\sigma$, and the interval boundaries $a$, $b$ and are defined in Appendix~\ref{app:deriv_Q}. Equation~\eqref{Q} is equivalent to the double Laplace transform obtained in Ref.~\cite{Fusai2000} for the time spent by a Brownian motion with drift in a band, which was applied there to the occupation time of GBM in the context of corridor options: setting $m=-r\sigma$, $l=\ln a/\sigma$, $u=\ln b/\sigma$,
$x=\ln x_0/\sigma$ in Theorem~1 of Ref.~\cite{Fusai2000}, where $r=\left(1-\frac{2\mu}{\sigma^{2}}\right)/2$, replacing
$\gamma-i\mu\to\gamma+p$ and $\gamma \to s+r^2\sigma^2/2$, and adding the
Laplace transforms of the delta function contributions at $T_{ab}=0$ and $T_{ab}=t$, one recovers
Eq.~\eqref{Q}. The form given here, in terms of the exponents $m_\pm$, is more
compact and convenient for the analysis of moments and stationary laws below.
Now, we are in a position to compute the first two moments of the occupation time by means of Eq.~\eqref{moments} and the above definitions. Since the expression for $\tilde{Q}(p,s|x_{0})$ depends on whether $x_0$ is below, above or inside the interval $[a,b]$, the moments have to be computed for each case separately.

\subsection{First two moments and \text{EB}}

We start by considering $x_0\in (0,a]$. Computing the first derivative with respect to $p$ of $\tilde{Q}(p,s|x_{0})$ as shown in Eq.~\eqref{moments}, using the first equation in Eq.~\eqref{Q} and setting $p=0$ we find after some lengthy algebraic calculations
\begin{eqnarray}
\left\langle T_{ab}(t|x_{0}\in (0,a])\right\rangle \underset{t\to\infty}{\approx}\left\{ \begin{array}{cc}
\frac{1}{2(\sigma r)^{2}}\left[\left(\frac{x_{0}}{a}\right)^{2r}-\left(\frac{x_{0}}{b}\right)^{2r}\right], & \sigma^2>2\mu\\
\frac{1}{|r|\sigma^{2}}\ln\left(\frac{b}{a}\right), & \sigma^2<2\mu\\
\sqrt{\frac{2t}{\pi\sigma^{2}}}\ln\left(\frac{b}{a}\right), & \sigma^2=2\mu
\end{array}\right.
\label{Tab1}
\end{eqnarray}
again the dimensionless parameter $r$ is
$$
r=\frac{1}{2}\left(1-\frac{2\mu}{\sigma^{2}}\right).
$$
Note that if $x_0\in (0,a]$, the mean occupation time in the long time limit is constant, except for $\sigma^2=2\mu$, for which it increases with time as $t^{1/2}$, which corresponds to the scaling found for BM in the interval $[-a,a]$ \cite{BaFlMe23}. This means that for $\sigma^2\neq 2\mu$ the trajectories do not enter the interval recurrently.

Computing now the second derivative of the characteristic function with respect to $p$ at $p=0$ as in Eq.~\eqref{moments} we get, in the long time limit,
\begin{eqnarray}
\left\langle T_{ab}(t|x_{0}\in (0,a])^{2}\right\rangle \nonumber\underset{t\to\infty}{\approx}\left\{ \begin{array}{cc}
\frac{1}{(\sigma r)^{4}}\left(\frac{x_{0}}{b}\right)^{2r}\left[\left(\frac{b}{a}\right)^{2r}-1-2r\ln\left(\frac{b}{a}\right)\right], & \sigma^2>2\mu\\
\frac{1}{2(\sigma r)^{4}}\left[\left(\frac{a}{b}\right)^{2|r|}+2r^{2}\ln^{2}\left(\frac{b}{a}\right)+2|r|\ln\left(\frac{b}{a}\right)-1\right], & \sigma^2<2\mu\\
\ln^{2}\left(\frac{b}{a}\right)\frac{t}{\sigma^{2}}, & \sigma^2=2\mu
\end{array}\right. .
\end{eqnarray}
Here again the time dependence for the case $\sigma^2=2\mu$ corresponds to the Brownian case in the interval $[-a,a]$ \cite{BaFlMe23}. The EB parameter follows from the definition in Eq.~\eqref{EB2} and the two previous expressions as
\begin{eqnarray}
\textrm{EB}_{ab}(x_{0}\in (0,a])=\left\{ \begin{array}{cc}
4\frac{(x_{0}/a)^{2r}-(x_{0}/b)^{2r}\left[1+2r\ln(b/a)\right]}{\left[(x_{0}/a)^{2r}-(x_{0}/b)^{2r}\right]^{2}}-1, & \sigma^2>2\mu\\
\frac{(a/b)^{2|r|}+2|r|\ln(b/a)-1}{2r^{2}\ln^{2}(b/a)}, & \sigma^2<2\mu\\
\frac{\pi}{2}-1, & \sigma^2=2\mu
\end{array}\right. .
\label{eab1}
\end{eqnarray}

We find that the EB parameter for the case $\sigma^2=2\mu$ is independent of the interval width and of the parameters $\sigma$ and $\mu$. We see that as expected the specific value $\pi/2 -1$ matches the value found for the BM in the interval $[-a,a]$ \cite{BaFlMe23}.

\begin{figure}
    \centering
    \includegraphics[width=0.99\linewidth]{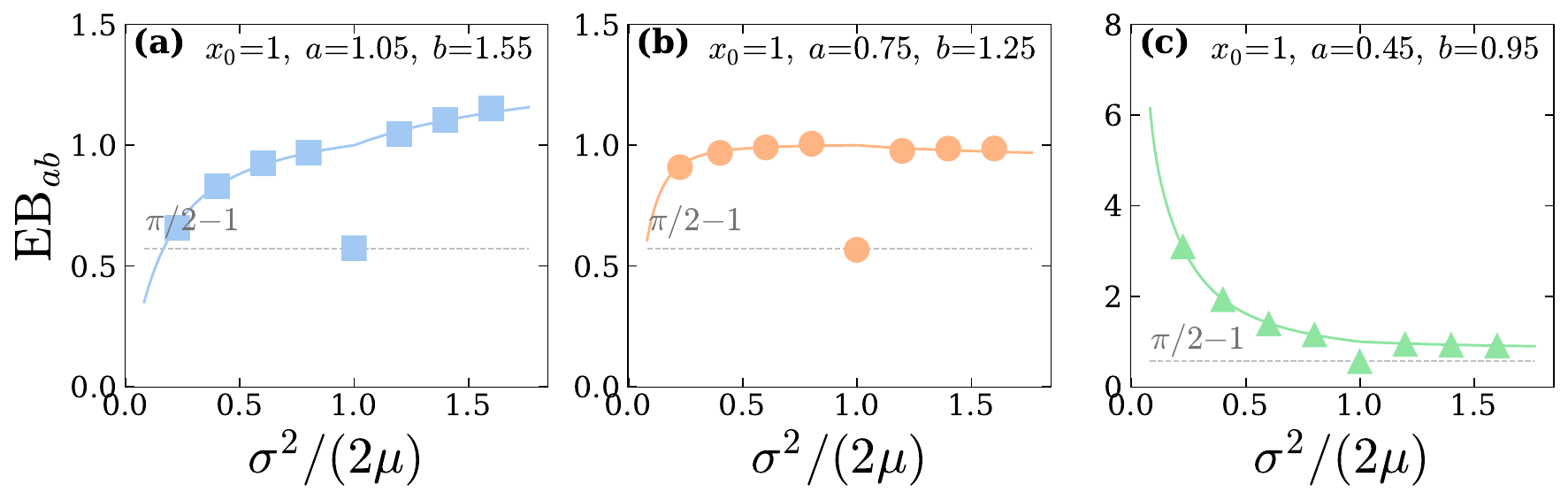}%
   \caption{Ergodicity breaking parameter $\mathrm{EB}_{ab}$ of the occupation time $T_{ab}$ in the interval $[a,b]$ as a function of the noise-to-drift ratio $\sigma^2/2\mu$, for $x_0=1$ and $\mu=0.05$. Left panel: $x_0\in(0,a]$; middle panel: $x_0\in[a,b]$; right panel: $x_0>b$.  Solid lines are the analytical predictions of Eqs.~\eqref{eab1}, \eqref{eab2} and \eqref{eab3}, respectively; symbols correspond to Monte Carlo simulations. The singular point $\sigma^2/2\mu=1$ ($r=0$) marks the transition from the transient  to the critical ($r=0$) regime, where $\mathrm{EB}_{ab}=\pi/2-1$ regardless of $x_0$ and of the interval width. For $\sigma^2/2\mu\neq1$, $\mathrm{EB}_{ab}$ retains a non-universal dependence on $x_0$, $[a,b]$, and the noise-to-drift ratio $\sigma^2/2\mu$.}
    \label{fig:EB_Tab}
\end{figure}

We proceed analogously for $x_0\in [a,b]$. From Eq.~\eqref{moments} we compute the mean and mean square occupation time using the second equation in Eq.~\eqref{Q}. We find
\begin{eqnarray}
\left\langle T_{ab}(t|x_{0}\in [a,b])\right\rangle \underset{t\to\infty}{\approx}\left\{ \begin{array}{cc}
\frac{1}{r\sigma^{2}}\ln\left(\frac{x_{0}}{a}\right)+\frac{1}{2(\sigma r)^{2}}\left[1-\left(\frac{x_{0}}{b}\right)^{2r}\right], & \sigma^2>2\mu\\
\frac{1}{\sigma^{2}|r|}\ln\left(\frac{b}{x_{0}}\right)+\frac{1}{2(\sigma r)^{2}}\left[1-\left(\frac{a}{x_{0}}\right)^{2|r|}\right], & \sigma^2<2\mu\\
\sqrt{\frac{2t}{\pi\sigma^{2}}}\ln\left(\frac{b}{a}\right), & \sigma^2=2\mu
\end{array}\right.
\label{Tab2}
\end{eqnarray}
for the mean occupation time in the long time limit and
\begin{eqnarray}
\left\langle T_{ab}(t|x_{0}\in [a,b])^{2}\right\rangle \nonumber\underset{t\to\infty}{\approx}\left\{ \begin{array}{cc}
\frac{1}{2(\sigma r)^{4}}\left[\left(\frac{a}{b}\right)^{2r}+\left(\frac{x_{0}}{b}\right)^{2r}\left[2r\ln\left(\frac{ax_{0}}{b^{2}}\right)-3\right]+2\left[r\ln\left(\frac{a}{x_{0}}\right)-1\right]^{2}\right], & \sigma^2>2\mu\\
\frac{1}{2(\sigma r)^{4}}\left[\left(\frac{a}{b}\right)^{2|r|}-\left(\frac{a}{x_{0}}\right)^{2|r|}\left[2|r|\ln\left(\frac{bx_{0}}{a^{2}}\right)+3\right]+2\left[|r|\ln\left(\frac{x_{0}}{b}\right)-1\right]^{2}\right], & \sigma^2<2\mu\\
\ln^{2}\left(\frac{b}{a}\right)\frac{t}{\sigma^{2}}, & \sigma^2=2\mu
\end{array}\right.
\end{eqnarray}
for the mean square occupation time in the long time limit. The ergodicity breaking parameter in this case is
\begin{eqnarray}
\textrm{EB}_{ab}(x_{0}\in [a,b])=\left\{ \begin{array}{cc}
2\frac{\left(\frac{a}{b}\right)^{2r}+\left(\frac{x_{0}}{b}\right)^{2r}\left[2r\ln\left(\frac{ax_{0}}{b^{2}}\right)-3\right]+2\left[r\ln\left(\frac{x_{0}}{a}\right)+1\right]^{2}}{\left[2r\ln\left(\frac{x_{0}}{a}\right)+1-\left(\frac{x_{0}}{b}\right)^{2r}\right]^{2}}-1, & \sigma^2>2\mu\\
2\frac{\left(\frac{a}{b}\right)^{2|r|}-\left(\frac{a}{x_{0}}\right)^{2|r|}\left[2|r|\ln\left(\frac{bx_{0}}{a^{2}}\right)+3\right]+2\left[|r|\ln\left(\frac{x_{0}}{b}\right)-1\right]^{2}}{\left[2|r|\ln\left(\frac{b}{x_{0}}\right)+1-\left(\frac{a}{x_{0}}\right)^{2|r|}\right]^{2}}-1, & \sigma^2<2\mu\\
\frac{\pi}{2}-1, & \sigma^2=2\mu
\end{array}\right. .
\label{eab2}
\end{eqnarray}

For $x_0\in [b,+\infty)$ we make use of the third solution of Eq.~\eqref{Q} and proceed as for the previous cases. The mean occupation time in the long time limit reads
\begin{eqnarray}
\left\langle T_{ab}(t|x_{0}>b)\right\rangle \underset{t\to\infty}{\approx}\left\{ \begin{array}{cc}
\frac{1}{r\sigma^{2}}\ln\left(\frac{b}{a}\right), & \sigma^2>2\mu\\
\frac{1}{2\left(\sigma r\right)^{2}}\left[\left(\frac{b}{x_{0}}\right)^{2|r|}-\left(\frac{a}{x_{0}}\right)^{2|r|}\right], & \sigma^2<2\mu\\
\sqrt{\frac{2t}{\pi\sigma^{2}}}\ln\left(\frac{b}{a}\right), & \sigma^2=2\mu
\end{array}\right.
\label{Tab3}
\end{eqnarray}
and the mean square occupation time is
\begin{eqnarray}
\left\langle T_{ab}(t|x_{0}>b)^{2}\right\rangle \nonumber\underset{t\to\infty}{\approx}\left\{ \begin{array}{cc}
\frac{1}{2(\sigma r)^{4}}\left[\left(\frac{a}{b}\right)^{2r}+2r^{2}\ln^{2}\left(\frac{b}{a}\right)+2r\ln\left(\frac{b}{a}\right)-1\right], & \sigma^2>2\mu\\
\frac{1}{(\sigma r)^{4}}\left\{ \left(\frac{b}{x_{0}}\right)^{2|r|}-\left(\frac{a}{x_{0}}\right)^{2|r|}\left[2|r|\ln\left(\frac{b}{a}\right)+1\right]\right\} , & \sigma^2<2\mu\\
\ln^{2}\left(\frac{b}{a}\right)\frac{t}{\sigma^{2}}, & \sigma^2=2\mu
\end{array}\right. .
\end{eqnarray}
Finally, the ergodicity breaking parameter reads
\begin{eqnarray}
\textrm{EB}_{ab}(x_{0}>b)=\left\{ \begin{array}{cc}
\frac{(a/b)^{2r}+2r\ln(b/a)-1}{2r^{2}\ln^{2}(b/a)}, & \sigma^2>2\mu\\
4\frac{\left(b/x_{0}\right)^{2|r|}-\left(a/x_{0}\right)^{2|r|}\left[2|r|\ln\left(b/a\right)+1\right]}{\left[\left(b/x_{0}\right)^{2|r|}-\left(a/x_{0}\right)^{2|r|}\right]^{2}}-1, & \sigma^2<2\mu\\
\frac{\pi}{2}-1, & \sigma^2=2\mu
\end{array}\right.
\label{eab3}
\end{eqnarray}

Unlike for BM, for GBM the results for the mean and the mean square occupation time depend in general on the initial condition $x_0$ even in the long time limit for $\sigma^2\neq2\mu$. Notice that when the walker starts on the side from which it is repelled ($x_0>b$ for $\sigma^2>2\mu$, and $x_0<a$ for $\sigma^2<2\mu$) there is no explicit dependence on $x_0$ in the expressions since the particle will cross the interval towards the attractor, and then $x_0$ is forgotten. On the other hand, when $\sigma^2=2\mu$, we have seen that the results are compatible with those of the BM in the interval $[-a,a]$, regardless of the initial condition.
In Fig.~\ref{fig:EB_Tab} we compare the results provided by Eqs.~\eqref{eab1}, \eqref{eab2} and \eqref{eab3} with simulations. Each panel (from left to right) corresponds to one of the above equations, respectively. We see that the dependence of EB on the quotient $\sigma^2/2\mu$ is qualitatively different in each case: for $x_0<a$ EB increases with $\sigma^2/2\mu$, for $a<x_0<b$ EB is almost flat and for $x_0>b$ EB decreases with $\sigma^2/2\mu$. We also note that the dependence of EB on $\sigma^2/2\mu$ is not continuous due to the singular point at $\sigma^2/2\mu=1$.

\subsection{PDF}

For $\sigma^2\neq 2\mu$ the first two moments reach a stationary value which suggests that the PDF reaches a stationary state. The solution for the PDF of the occupation time at the stationary state (i.e., in the long time limit) can be found in the Laplace space by computing the limit $P_s(p|x_0)=\lim_{s\to 0}[s\tilde{Q}(p,s|x_0)]$ using the expressions given in Eq.~\eqref{Q}. This has to be done with care because the parameter $\sigma^2$ may be larger, smaller or equal to $2\mu$, which are going to lead to different shapes of the PDF. For example, taking the limit $s\to 0$ of $m_{\pm}(s)$ is not trivial. From Eq.~\eqref{mmm}, if $\sigma^2>2\mu$ then $\lim_{s\to0}m_+(s)=(\sigma^2-2\mu)/\sigma^2$ and $\lim_{s\to0}m_-(s)=0$ but if $\sigma^2<2\mu$ then $\lim_{s\to0}m_+(s)=0$ and $\lim_{s\to0}m_-(s)=(\sigma^2-2\mu)/\sigma^2$. Finally, the case $\sigma^2=2\mu$ will be considered separately. Performing the limits we find for $\sigma^2>2\mu$,
\begin{eqnarray}
P_{s}(p|x_{0}\in(0,a])&=&1-\frac{p\left(x_{0}/a\right)^{2r}\left[\varphi(b,p)^{2}-\varphi(a,p)^{2}\right]}{\left[p+r\sigma\phi_{+}(p)\right]\varphi(b,p)^{2}-\left[p+r\sigma\phi_{-}(p)\right]\varphi(a,p)^{2}},\nonumber\\
P_{s}(p|x_{0}\in[a,b])&=&\frac{\sigma r\left(x_{0}/a\right)^{r}\varphi(\frac{ab^{2}}{x_{0}},p)\left[\phi_{+}(p)-\phi_{-}(p)\varphi(\frac{x_{0}}{b},p)^{2}\right]}{\left[p+r\sigma\phi_{+}(p)\right]\varphi(b,p)^{2}-\left[p+r\sigma\phi_{-}(p)\right]\varphi(a,p)^{2}}\nonumber\\
P_{s}(p|x_{0}>b)&=&\frac{2\sigma r\left(b/a\right)^{r}\varphi(ab,p)\left[\phi_{+}(p)-r\sigma\right]}{\left[p+r\sigma\phi_{+}(p)\right]\varphi(b,p)^{2}-\left[p+r\sigma\phi_{-}(p)\right]\varphi(a,p)^{2}}
\label{ps1}
\end{eqnarray}
where we have defined the quantities
$$\varphi(\xi,p)=\xi^{\frac{1}{\sigma}\sqrt{2p+r^{2}\sigma^{2}}},\quad\phi_{\pm}(p)=r\sigma\pm\sqrt{2p+r^{2}\sigma^{2}}. $$

For $\sigma^2<2\mu$ we obtain the following result:
\begin{eqnarray}
    P_{s}(p|x_{0}\in(0,a])&=&\frac{2\sigma r\left(a/b\right)^{r}\varphi(ab,p)\left[\phi_{+}(p)-r\sigma\right]}{\left[p+r\sigma\phi_{+}(p)\right]\varphi(a,p)^{2}-\left[p+r\sigma\phi_{-}(p)\right]\varphi(b,p)^{2}}\nonumber\\
    P_{s}(p|x_{0}\in[a,b])&=&\frac{\sigma r\left(x_{0}/b\right)^{r}\varphi(\frac{a^{2}b}{x_{0}},p)\left[\phi_{+}(p)-\phi_{-}(p)\varphi(\frac{x_{0}}{a},p)^{2}\right]}{\left[p+r\sigma\phi_{+}(p)\right]\varphi(a,p)^{2}-\left[p+r\sigma\phi_{-}(p)\right]\varphi(b,p)^{2}}\nonumber\\
P_{s}(p|x_{0}>b)&=&1+\frac{p\left(x_{0}/b\right)^{2r}\left[\varphi(b,p)^{2}-\varphi(a,p)^{2}\right]}{\left[p+r\sigma\phi_{+}(p)\right]\varphi(a,p)^{2}-\left[p+r\sigma\phi_{-}(p)\right]\varphi(b,p)^{2}}.
\label{ps2}
\end{eqnarray}

\begin{figure}
    \centering
    \includegraphics[width=0.8\linewidth]{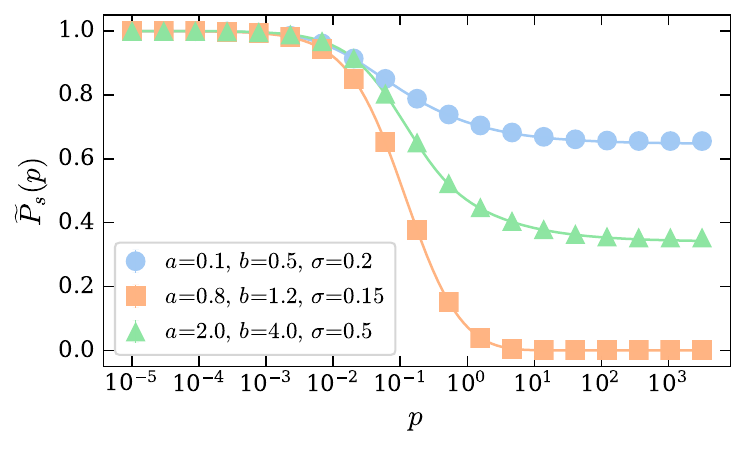}%
    \caption{Stationary generating function $P_s(p|x_0)$ (Laplace transform of
    the stationary PDF of $T_{ab}$) as a function of $p$, with $x_0=1$ and $\mu=0.05$. Blue circles correspond to $x_0\in(0,a]$; orange squares correspond to $x_0\in[a,b]$; green triangles correspond to $x_0>b$.
    Lines are the analytical predictions of Eqs.~\eqref{ps1} (for
    $\sigma^2>2\mu$) and \eqref{ps2} (for $\sigma^2<2\mu$); symbols
    correspond to Monte Carlo simulations.}
    \label{fig:PDF_laplace_Tab}
\end{figure}
Eqs. \eqref{ps1} and \eqref{ps2} follow from Eq.~\eqref{Q}, or equivalently from Theorem~1 of
Ref.~\cite{Fusai2000}, as the limit $P_s(p|x_0)=\lim_{s\to0}s\tilde Q(p,s|x_0)$.
We would like to perform the inverse Laplace transform of Eqs.~\eqref{ps1} and \eqref{ps2}, but it is not possible to do it analytically. For this reason we compare in Fig.~\ref{fig:PDF_laplace_Tab} the stationary PDF of $T_{ab}$ provided by Eqs.~\eqref{ps1} and \eqref{ps2} with numerical simulations in Laplace space. We observe an excellent agreement.

As established above, Eqs.~\eqref{ps1} and \eqref{ps2} cannot be inverted
analytically from Laplace space. They nevertheless give access to the PDF
of $T_{ab}$ in limiting regimes. On the one hand, the limit of large $p$
gives the behavior at short times. On the other hand, the tail at long
times cannot be obtained from the opposite limit, since an expansion for
small $p$ only yields the moments of $T_{ab}(\infty)$, which describe its
typical values. To reach the tail, we must instead consider negative values
of $p$. There the weight $e^{-pT_{ab}}$ amplifies large occupation times,
so $P_s(p|x_0)=\langle e^{|p|T_{ab}}\rangle$ remains finite only as long as
the distribution decays faster than $e^{-|p|T_{ab}}$. The point where the
transform breaks down thus gives the decay rate of the tail. Moreover,
since $P_s(T_{ab}|x_0)\geq 0$, this point is the rightmost singularity of
the transform and lies on the negative real axis, at $p=-k_c$. Inverting
near this pole (see Appendix~\ref{app:tail}) gives

\begin{equation}
P_{s}(T_{ab}|x_{0})\underset{T_{ab}\gg L^{2}/\sigma^{2}}{\approx}A(x_{0})\,e^{-k_{c}T_{ab}},
\label{eq:tail_kc}
\end{equation}
where 
$$
k_c=\frac{\sigma^2}{2}\left(r^2+\gamma_c^2\right),
$$
where $L = \ln(b/a)$, $\gamma_c$ is the root of \eqref{eq:app_gamma},
and the amplitude $A(x_0)$ depends on the initial condition and the model parameters as
\begin{equation}
A(x_0)=
\begin{cases}
\kappa(b/a)^{|r|}, & x_0\geq b\ (\sigma^2>2\mu),\quad x_0\leq a\ (\sigma^2<2\mu),\\[6pt]
\kappa(b/a)^{|r|/2}\left(\dfrac{x_0}{\sqrt{ab}}\right)^{r}
\dfrac{\cos\left[\gamma_c\ln\left(x_0/\sqrt{ab}\right)\right]}{\cos(\gamma_cL/2)},
& a\leq x_0\leq b,\\[12pt]
\kappa(x_0/a)^{2r}, & x_0\leq a\ (\sigma^2>2\mu),\\[4pt]
\kappa(b/x_0)^{2|r|}, & x_0\geq b\ (\sigma^2<2\mu),
\end{cases}
\label{eq:A_x0}
\end{equation}
with
\begin{equation*}
\kappa=\frac{2|r|\sigma^2\gamma_c^2}{2|r|+L\left(\gamma_c^2+r^2\right)} 
\end{equation*}
The decay rate $k_c$ is independent of $x_0$ and of the sign of $r$.
For $L\to\infty$,
$\gamma_c\to0$ and $k_c\to r^2\sigma^2/2$, the decay rate of $T_a$ in
Eq.~\eqref{Psta}. Corrections to Eq.~(\ref{eq:tail_kc}) are of order
$e^{-(k_2-k_c)T_{ab}}$, where $k_2=\sigma^2(r^2+\gamma_2^2)/2$ and
$\gamma_2\in(\pi/L,2\pi/L)$ is the smallest root of
$\tan(\gamma L/2)=-\gamma/|r|$, the next zero of the denominator. Since
$k_2-k_c\geq\sigma^2\pi^2/(2L^2)$, Eq.~(\ref{eq:tail_kc}) is accurate for
$T_{ab}\gg L^2/\sigma^2$.

\begin{figure}
    \centering
    \includegraphics[width=0.8\linewidth]{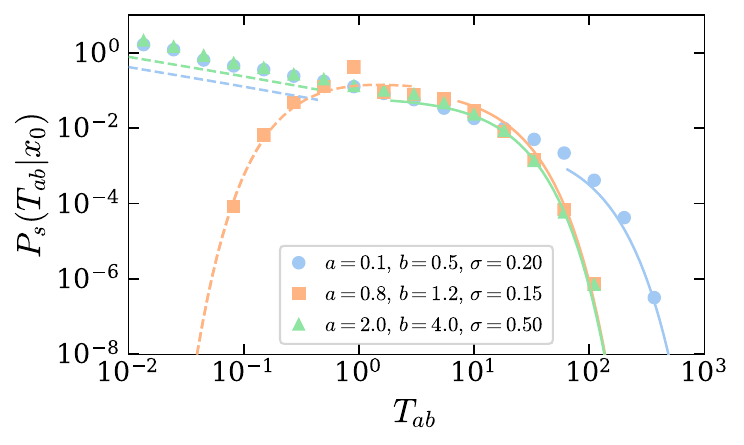}%
   \caption{Stationary probability density function (PDF) $P_s(T_{ab}\mid x_0)$ of the occupation time $T_{ab}$ for three different configurations of the observation interval, with fixed initial position $x_0=1$ and $\mu=0.05$. For the blue circles, the initial position lies above the interval ($x_0>b$), for the orange squares, inside the interval ($x_0\in[a,b]$), and for the green triangles, below the interval ($x_0<a$). Symbols represent histograms obtained from simulations. Solid lines show the asymptotic long-time theoretical predictions, given by Eq.~\eqref{eq:tail_kc}, while dashed lines show the short-time approximation given by Eq.~\eqref{ps11} or Eq.~\eqref{ps22}, as appropriate.}
    \label{fig:PDF_Tab}
\end{figure}

To analyze the stationary PDF for short occupation times we consider large $p$, in particular $p\gg \sigma^2r^2$. To this end we define the small parameter $\delta = \sigma^2r^2/2p$. Approximating the expressions in Eq.~\eqref{ps1} for small $\delta$ we obtain
\begin{eqnarray}
    P_{s}(p|x_{0})\underset{\delta\ll1}{\approx}\left\{ \begin{array}{cc}
1-\left(\frac{x_{0}}{a}\right)^{2r} + 2\left( \frac{x_0}{a} \right)^{2r}\sqrt{\delta}, & x_{0}\in(0,a]\\
2\left(\frac{x_{0}}{a}\right)^{r}\sqrt{\delta}\left(\frac{a}{x_{0}}\right)^{\frac{r}{\sqrt{\delta}}}, & x_{0}\in[a,b]\\
4\left(\frac{b}{a}\right)^{r}\sqrt{\delta}\left(\frac{a}{b}\right)^{\frac{r}{\sqrt{\delta}}}, & x_{0}\in[b,+\infty)
\end{array}\right. .
\end{eqnarray}
Performing the inverse Laplace transform with respect to $p$ of the above equation we finally find for $\sigma^2>2\mu$

\begin{eqnarray}
    P_{s}(T_{ab}|x_0)\underset{T_{ab}\ll1/(\sigma r)^{2}}{\approx}\left\{ \begin{array}{cc}
\left[1-\left(\frac{x_{0}}{a}\right)^{2r}\right]\delta(T_{ab})
+\left(\frac{x_{0}}{a}\right)^{2r}
\frac{\sqrt{2}\,\sigma r}{\sqrt{\pi T_{ab}}}
, & x_{0}\in(0,a]\\
\frac{\sqrt{2}\sigma r}{\sqrt{\pi T_{ab}}}\left(\frac{x_{0}}{a}\right)^{r}\exp\left[-\frac{\ln^{2}(x_{0}/a)}{2\sigma^{2}T_{ab}}\right], & x_{0}\in[a,b]\\
\frac{2\sqrt{2}\sigma r}{\sqrt{\pi T_{ab}}}\left(\frac{b}{a}\right)^{r}\exp\left[-\frac{\ln^{2}(b/a)}{2\sigma^{2}T_{ab}}\right], & x_{0}\in[b,+\infty)
\end{array}\right.
\label{ps11}
\end{eqnarray}
Proceeding analogously for $\sigma^2<2\mu$ we find from Eq.~\eqref{ps2}

\begin{eqnarray}
    P_{s}(T_{ab}|x_0)\underset{T_{ab}\ll1/(\sigma r)^{2}}{\approx}\left\{ \begin{array}{cc}
\frac{2\sqrt{2}\sigma|r|}{\sqrt{\pi T_{ab}}}\left(\frac{b}{a}\right)^{|r|}\exp\left[-\frac{\ln^{2}(b/a)}{2\sigma^{2}T_{ab}}\right], & x_{0}\in(0,a]\\
\frac{\sqrt{2}\sigma|r|}{\sqrt{\pi T_{ab}}}\left(\frac{b}{x_{0}}\right)^{|r|}\exp\left[-\frac{\ln^{2}(b/x_{0})}{2\sigma^{2}T_{ab}}\right], & x_{0}\in[a,b]\\
\left[1-\left(\frac{x_{0}}{b}\right)^{-2|r|}\right]\delta(T_{ab}) + \left(\frac{x_{0}}{b}\right)^{-2|r|}
\frac{\sqrt{2}\,\sigma |r|}{\sqrt{\pi T_{ab}}}, & x_{0}\in[b,+\infty)
\end{array}\right.
\label{ps22}
\end{eqnarray}
Note that when $\sigma^2>2\mu$ (i.e., $x(t)$ decays to 0 in the long time
limit), Eq.~\eqref{ps11} shows that, for $x_0\in(0,a]$, the stationary PDF
contains the singular contribution $[1-(x_0/a)^{2r}]\delta(T_{ab})$, while for
$x_0>a$ it vanishes as $T_{ab}\to0$. This is as expected: a walker starting
below the interval reaches it only with probability $(x_0/a)^{2r}<1$, so that
$T_{ab}=0$ with probability $1-(x_0/a)^{2r}$. The opposite happens when
$\sigma^2<2\mu$: trajectories starting below or inside the interval reach it
with probability one, and $T_{ab}=0$ has a finite probability,
$1-(b/x_0)^{2|r|}$, only for $x_0\in[b,+\infty)$ [Eq.~\eqref{ps22}]. In Fig.~\ref{fig:PDF_Tab} we have plotted the large and small $T_{ab}$ behavior of $P_s(T_{ab}|x_0)$ for different initial conditions against numerical simulations, and we find that the behavior is well captured by the approximations. 

The case $\sigma^2=2\mu$ is singular and the expression for the PDF of the occupation time must be computed directly from Eq.~\eqref{FK} (see Appendix~\ref{app:ld} for details). In this case, no stationary state is reached since the moments depend explicitly on time. For large $T_{ab}$ and $t$ the limiting PDF is given by the half Gaussian distribution
\begin{eqnarray}
   P(T_{ab},t|x_{0})\underset{T_{ab},t\to\infty}{\approx}\frac{1}{\sqrt{\pi\beta t}}e^{-\frac{T_{ab}^{2}}{4\beta t}},\quad\beta=\frac{1}{2\sigma^{2}}\ln^{2}(b/a),
    \label{ld}
\end{eqnarray}
regardless of the value of $x_0$. Not surprisingly, the half Gaussian PDF also corresponds to the one found for BM in the interval $[-a,a]$ \cite{BaFlMe23}.

When $\sigma^2 \neq 2\mu$, GBM is strictly transient. Driven by either deterministic drift or multiplicative fluctuations ($\sim \sigma x$), the walker eventually escapes the finite interval $[a,b]$ permanently—either collapsing to $0$ (for $\sigma^2 > 2\mu$) or diverging to $+\infty$ (for $\sigma^2 < 2\mu$). As a consequence, $T_{ab}(t)$ saturates into a finite random variable at long times. The convergence of $P(T_{ab}, t|x_0)$ to a stationary distribution $P_s(T_{ab}|x_0)$ simply reflects that the probability density has stopped evolving in time. Crucially, because this limiting random variable varies significantly from one trajectory realization to another and retains an explicit memory of the initial position $x_0$, its variance across the ensemble remains strictly positive, i.e., EB is a non-zero constant indicating WEB. In this context, long-time stationarity of a functional is not a signature of ergodic time-averaging, but rather a direct consequence of the persistence of inter-trajectory heterogeneity. In Fig.~\ref{fig4} we can see how trajectories for different values of $x_0$ behave in the different regimes.

This behavior fundamentally contrasts with the
statistics of $T_{ab}(t)$ of standard BM for three reasons. First,
one-dimensional additive BM is recurrent, revisiting the interval $[a,b]$ infinitely many times. Consequently, $T_{ab}(t)$ grows indefinitely without bound ($\langle T_{ab}(t) \rangle \sim t^{1/2}$). Conversely, non-critical GBM ($\sigma^2 \neq 2\mu$) is transient, causing $T_{ab}(t)$ to saturate. Second, because occupation time accumulates indefinitely in BM, $P(T_{ab}, t|x_0)$ never reaches a stationary state; instead, it obeys a non-stationary scaling form $P(T_{ab}, t) \sim t^{-1/2} f(T_{ab}/\sqrt{t})$. In contrast, GBM develops a genuine stationary PDF $P_s(T_{ab}|x_0)$ with exponential tail. And third, for BM the ergodicity breaking parameter $\text{EB} = \pi/2 - 1 \approx 0.5708$, which is completely independent of $x_0$ and the interval bounds $[a,b]$. Initial condition memory is fully erased in the long time limit. In sharp contrast, for non-critical GBM, $\text{EB}$ is \textit{non-universal} and in general retains a permanent, parametric dependence on $x_0$, the spatial domain $[a,b]$, and the drift parameter $r$.
It is only at the singular critical point $\sigma^2 = 2\mu$ that transience in GBM is lifted. Under the logarithmic transformation $y = \ln x$, the multiplicative process reduces to a driftless BM. At this boundary, saturation disappears, non-stationary diffusion is restored ($\langle T_{ab} \rangle \sim t^{1/2}$), initial memory $x_0$ drops out of the scaling limit, and the universal additive value $\text{EB} = \pi/2 - 1$ is exactly recovered.

\section{Time below a threshold}
\label{sec:threshold}
Consider the threshold value $x=a$. The time below the threshold is the occupation time in the interval $[0,a]$ during the time interval $[0,t]$:
\begin{eqnarray}
 T_{a}(t)=\int_0^t \mathds{1}_{[0,a]}(x(\tau))d\tau.
\end{eqnarray}
In this case we need to solve the differential equation
\begin{eqnarray}
    s\tilde{Q}(p,s|x_{0})-1=\frac{\sigma^{2}x_{0}^{2}}{2}\frac{d^{2}\tilde{Q}(p,s|x_{0})}{dx_{0}^{2}}+\mu x_{0}\frac{d^{}\tilde{Q}(p,s|x_{0})}{dx_{0}^{}}-p\mathds{1}_{[0,a]}(x_{0})\tilde{Q}(p,s|x_{0}),
    \label{ode2}
\end{eqnarray}
in the regions $0<x_0<a$ and $x_0>a$ and match the solutions and their derivatives at $x_0=a$. Performing the calculations we get the following solution
\begin{eqnarray}
    \tilde{Q}(p,s|x_{0})=\left\{ \begin{array}{cc}
\frac{1}{s+p}\left[1+\frac{p}{s}\frac{m_{-}(s)}{m_{-}(s)-m_{+}(s+p)}\left(\frac{x_{0}}{a}\right)^{m_{+}(s+p)}\right], & x_{0}\in(0,a]\\
\frac{1}{s}\left[1+\frac{p}{s+p}\frac{m_{+}(s+p)}{m_{-}(s)-m_{+}(s+p)}\left(\frac{x_{0}}{a}\right)^{m_{-}(s)}\right], & x_{0}\in[a,+\infty)
\end{array}\right. .
\label{sol2}
\end{eqnarray}
Equation~\eqref{sol2} is equivalent to known results for the time spent by a drifted
Brownian motion on a half-line: it follows from Eq.~(9.16) of
Ref.~\cite{Borodin2017} after the reflection $y\to-y$, from the zero-jump limit of
Theorem~3.2 of Ref.~\cite{CaiChenWan2010}, and from Eqs.~(7)--(9) of
Ref.~\cite{Barkai2006}; for GBM it underlies the pricing of step options~\cite{Linetsky1999}.
The mean of $T_a(t)$ for $x_0\in(0,a]$ is found from Eq.~\eqref{moments} with Eq.~\eqref{sol2}. In the long time limit,
\begin{eqnarray}
\left\langle T_{a}(t|x_{0}\in(0,a])\right\rangle \underset{t\to\infty}{\approx}\left\{ \begin{array}{cc}
t, & \sigma^{2}>2\mu\\
\frac{1}{2\left(\sigma r\right)^{2}}\left[1-2|r|\ln\left(\frac{x_{0}}{a}\right)\right], & \sigma^{2}<2\mu\\
t/2, & \sigma^{2}=2\mu
\end{array}\right.
\label{Taq}
\end{eqnarray}
and the mean square
\begin{eqnarray}
\left\langle T_{a}(t|x_{0}\in(0,a])^{2}\right\rangle \underset{t\to\infty}{\approx}\left\{ \begin{array}{cc}
t^{2}, & \sigma^{2}>2\mu\\
\frac{1}{(\sigma r)^{4}}\left[1-|r|\ln\left(\frac{x_{0}}{a}\right)\right]^{2}, & \sigma^{2}<2\mu\\
3t^{2}/8, & \sigma^{2}=2\mu
\end{array}\right.
\end{eqnarray}
so that
\begin{eqnarray}
\text{EB}_{a}(x_0\in(0,a])=\left\{ \begin{array}{cc}
0, & \sigma^{2}>2\mu\\
\frac{3+4|r|\ln\left(\frac{a}{x_{0}}\right)}{\left[1+2|r|\ln\left(\frac{a}{x_{0}}\right)\right]^{2}}, & \sigma^{2}<2\mu\\
1/2, & \sigma^{2}=2\mu
\end{array}\right.
\label{ea1}
\end{eqnarray}
For $x_0\in [a,\infty)$, using Eq.~\eqref{moments} with Eq.~\eqref{sol2}, we get
\begin{eqnarray}
   \left\langle T_{a}(t|x_{0}>a)\right\rangle \underset{t\to\infty}{\approx}\left\{ \begin{array}{cc}
t, & \sigma^{2}>2\mu\\
\frac{1}{2\left(\sigma r\right)^{2}}\left(\frac{a}{x_{0}}\right)^{2|r|}, & \sigma^{2}<2\mu\\
t/2, & \sigma^{2}=2\mu
\end{array}\right.
\label{Taq2}
\end{eqnarray}
and
\begin{eqnarray}
\left\langle T_{a}(t|x_{0}>a)^{2}\right\rangle \underset{t\to\infty}{\approx}\left\{ \begin{array}{cc}
t^{2}, & \sigma^{2}>2\mu\\
\frac{1}{(\sigma r)^{4}}\left(\frac{a}{x_{0}}\right)^{2|r|}, & \sigma^{2}<2\mu\\
3t^{2}/8, & \sigma^{2}=2\mu
\end{array}\right.
\end{eqnarray}
so that
\begin{eqnarray}
\text{EB}_{a}(x_0>a)=\left\{ \begin{array}{cc}
0, & \sigma^{2}>2\mu\\
4\left(\frac{x_{0}}{a}\right)^{2|r|}-1, & \sigma^{2}<2\mu\\
1/2, & \sigma^{2}=2\mu
\end{array}\right. .
\label{ea2}
\end{eqnarray}

\begin{figure}
    \centering
    \includegraphics[width=0.99\linewidth]{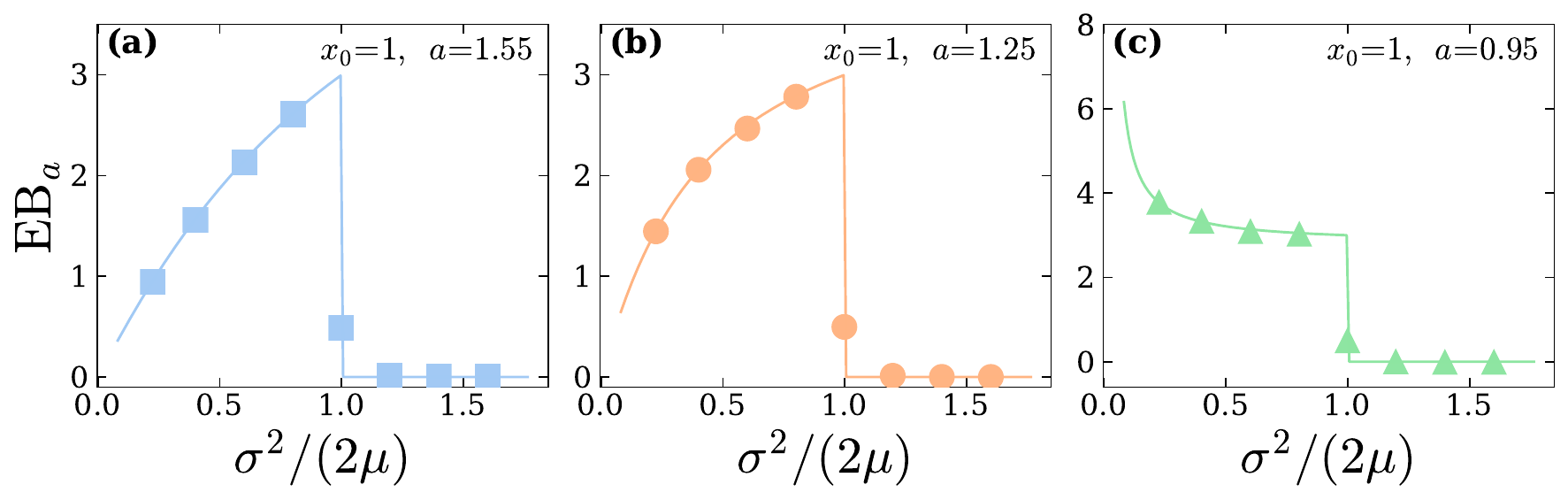}%
   \caption{Ergodicity breaking parameter $\mathrm{EB}_{a}$ of the occupation time $T_{a}$ in the interval $[0,a]$ as a function of the noise-to-drift ratio $\sigma^2/2\mu$, for $x_0=1$ and $\mu=0.05$. Left panel and middle panels: $x_0<a$; right panel: $x_0>a$. 
Solid lines are the analytical predictions of Eqs.~\eqref{ea1} and
\eqref{ea2}; symbols correspond to Monte Carlo simulations.
At $\sigma^2=2\mu$, $\mathrm{EB}_a=1/2$ for both initial conditions.
For $\sigma^2>2\mu$ ($r>0$), trajectories are attracted to $x=0$ and
$T_a\to t$, yielding $\mathrm{EB}_a=0$.
For $\sigma^2<2\mu$ ($r<0$), $T_a$ saturates and $\mathrm{EB}_a>0$
retains memory of $x_0$.}
    \label{fig:EB_Ta}
\end{figure}

We need to stress that the regime of EB$_a = 0$ arises from the attraction to the boundary $x=0$. Recall that when $\sigma^2>2\mu$, $x=0$ is an attractor while if $\sigma^2<2\mu$ the attractor is $x=\infty$. Then, when $\sigma^2>2\mu$ the trajectories will go to $x=0$, that is, they will spend most of their time in the interval $[0,a]$, indeed $\langle T_a (t) \rangle \sim t$, and thus EB$_a$ vanishes. Thus, this value of the EB$_a$ parameter arises not because the phase space is evenly sampled by all trajectories, but because all trajectories tend to the attractor at $x=0$. On the other hand, for $\sigma^2<2\mu$, the trajectories would typically not return to the interval and the inter-trajectory differences from the beginning of the evolution are what the EB$_a$ captures. For $\sigma^2=2\mu$ the first and second moments, as well as the EB parameter, correspond to those of the half occupation time of a BM \cite{bel2005weak}. In Fig.~\ref{fig:EB_Ta} we compare the theoretical results reported by Eqs.~\eqref{ea1} and \eqref{ea2} with numerical simulations, where we can see this transition in the ergodic properties of this functional.

For $\sigma^2>2\mu$, since $T_a\to t$ in the long time limit, the limiting PDF is given by
\begin{eqnarray}
P(T_{a},t|x_{0})\underset{t\to\infty}{\approx}\delta(T_{a}-t).
\end{eqnarray}
This is as expected because for $\sigma^2>2\mu$ the trajectories approach zero with time, i.e., they spend most of the time within the interval, so that $T_a\sim t$ in the long time limit.

\begin{figure}
    \centering
    \includegraphics[width=0.8\linewidth]{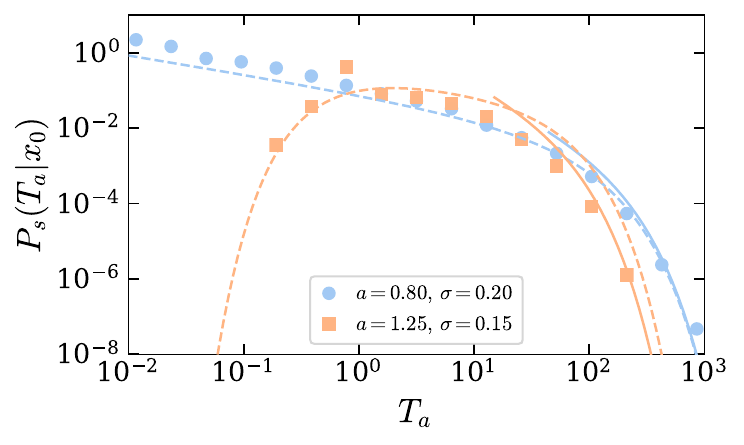}%
    \caption{Stationary probability density function (PDF) $P_s(T_{a}\mid x_0)$ of the occupation time $T_{a}$ for two different configurations of the upper observation limit, with fixed initial position $x_0=1$ and $\mu=0.05$. For the blue circles, the initial position lies above the limit ($x_0>a$), while for the orange squares, it is below the limit ($x_0<a$). Histograms correspond to Monte Carlo simulations; dashed lines are the analytical predictions of Eq.~\eqref{psp2}. For large $T_{a}$, both distributions decay as $T_{a}^{-3/2}\,e^{-r^2\sigma^2 T_{a}/2}$ [Eq.~\eqref{Psta}], with a rate independent of $x_0$, shown with solid lines.}
    \label{fig:PDF_Ta}
\end{figure}

For $\sigma^2<2\mu$, since the first two moments reach a stationary value, we expect that the PDF reaches a stationary state as well. To compute the PDF at the stationary state from the characteristic function we perform the limit $P_s(p|x_0)=\lim_{s\to 0}[s\tilde{Q}(p,s|x_0)]$. From Eq.~\eqref{sol2} we find
\begin{eqnarray}
    P_{s}(p|x_{0})=\left\{ \begin{array}{cc}
\frac{2\sigma|r|}{\sigma|r|+\sqrt{2p+\sigma^{2}r^{2}}}\left(\frac{a}{x_{0}}\right)^{|r|}\exp\left[-\frac{1}{\sigma}\ln\left(\frac{a}{x_{0}}\right)\sqrt{2p+\sigma^{2}r^{2}}\right], & x_{0}\in(0,a]\\
1-\frac{\sqrt{2p+\sigma^{2}r^{2}}-\sigma|r|}{\sqrt{2p+\sigma^{2}r^{2}}+\sigma|r|}\left(\frac{a}{x_{0}}\right)^{2|r|}, & x_{0}>a
\end{array}\right. .
\label{psp}
\end{eqnarray}
For $x_0=a$, Eq.~\eqref{psp} reduces to the Laplace transform of the total time
spent below a level by a BM with positive drift, obtained in Ref.~\cite{Imhof1986}.
We perform now the inverse Laplace transform of Eq.~\eqref{psp} by noting that its dependence on $p$ is through the term $p+\sigma^2r^2/2$. Then we use the first shifting property $\mathcal{L}_{p\to T_{a}}^{-1}[F(p+\sigma^{2}r^{2}/2)]=e^{-\sigma^{2}r^{2}T_{a}/2}\mathcal{L}_{p\to T_{a}}^{-1}[F(p)]$, where $F(\cdot)$ is an arbitrary function. Hence, from Eq.~\eqref{psp},
$$
P_{s}(T_{a}|x_{0})=\left\{ \begin{array}{cc}
\sqrt{2}\sigma|r|\left(\frac{a}{x_{0}}\right)^{|r|}e^{-\sigma^{2}r^{2}T_{a}/2}\mathcal{L}_{p\to T_{a}}^{-1}\left[\frac{\exp\left(-\alpha\sqrt{p}\right)}{\sqrt{p}+\frac{\sigma|r|}{\sqrt{2}}}\right], & x_{0}\in(0,a]\\
\delta(T_{a})-\left(\frac{a}{x_{0}}\right)^{2|r|}e^{-\sigma^{2}r^{2}T_{a}/2}\mathcal{L}_{p\to T_{a}}^{-1}\left(\frac{\sqrt{p}-\sigma|r|/\sqrt{2}}{\sqrt{p}+\sigma|r|/\sqrt{2}}\right), & x_{0}>a
\end{array}\right.
$$
where
$$
\quad\alpha=\frac{\sqrt{2}}{\sigma}\ln\left(\frac{a}{x_{0}}\right).
$$
The above inversions can be exactly computed with the help of the following formulas (see Ref.~\cite{Pru}, formula 2.1.7.22)
$$
\mathcal{L}_{p\to T_{a}}^{-1}\left(\frac{1}{\sqrt{p}+b}\right)=\frac{1}{\sqrt{\pi T_{a}}}-be^{b^{2}T_{a}}\textrm{erfc}\left(b\sqrt{T_{a}}\right)
$$
and (see Ref.~\cite{Pru}, formula 2.2.3.3)
$$
\mathcal{L}_{p\to T_{a}}^{-1}\left(\frac{e^{-\alpha\sqrt{p}}}{\sqrt{p}+b}\right)=\frac{e^{-\frac{\alpha^{2}}{4T_{a}}}}{\sqrt{\pi T_{a}}}-be^{\alpha b+b^{2}T_{a}}\textrm{erfc}\left(\frac{\alpha}{2\sqrt{T_{a}}}+b\sqrt{T_{a}}\right).
$$
We finally find
\begin{eqnarray}
P_{s}(T_{a}|x_{0}<a)&=&\sqrt{2}\sigma|r|\left(\frac{a}{x_{0}}\right)^{|r|}\left[\frac{e^{-\frac{r^{2}\sigma^{2}}{2}T_{a}-\frac{\alpha^{2}}{4T_{a}}}}{\sqrt{\pi T_{a}}}-\frac{\sigma|r|}{\sqrt{2}}\left(\frac{a}{x_{0}}\right)^{|r|}\text{erfc}\left(\frac{\alpha}{2\sqrt{T_{a}}}+\frac{\sigma|r|}{\sqrt{2}}\sqrt{T_{a}}\right)\right]
\nonumber\\
P_{s}(T_{a}|x_{0}>a)&=&\left[1-\left(\frac{a}{x_{0}}\right)^{2|r|}\right]\delta(T_{a})\nonumber\\
&+&\sqrt{2}\sigma|r|\left(\frac{a}{x_{0}}\right)^{2|r|}\left[\frac{e^{-\frac{r^{2}\sigma^{2}}{2}T_{a}}}{\sqrt{\pi T_{a}}}-\frac{\sigma|r|}{\sqrt{2}}\textrm{erfc}\left(\frac{\sigma|r|}{\sqrt{2}}\sqrt{T_{a}}\right)\right]
\label{psp2}
\end{eqnarray}
Equation~\eqref{psp} coincides with Eq.~(9.17) of Ref.~\cite{Borodin2017}, and
Eq.~\eqref{psp2} with the result in Ref.~\cite{Imhof1986}.
For $T_a\gg1/(r^2\sigma^2)$, both stationary PDFs decay as
\begin{equation}
P_{s}(T_{a}|x_{0})\underset{T_{a}\gg1/(r^{2}\sigma^{2})}{\approx}\sqrt{\frac{2}{\pi}}\,\frac{B(x_{0})}{|r|\sigma}\,\frac{e^{-r^{2}\sigma^{2}T_{a}/2}}{T^{3/2}_{a}},
\label{Psta}
\end{equation}
where
$$
B(x_0)=\begin{cases}
\left[1+|r|\ln(a/x_0)\right](a/x_0)^{|r|}, & x_0\leq a,\\[4pt]
(a/x_0)^{2|r|}, & x_0\geq a,
\end{cases}
$$
as follows from Eq.~\eqref{psp2} using
$\mathrm{erfc}(z)\simeq e^{-z^2}[1-1/(2z^2)]/(\sqrt{\pi}z)$ for large $z$. We can see that the decay rate does not depend on $x_0$, which only enters the amplitude, just like in Eq.~\eqref{eq:tail_kc} (see Fig.~\ref{fig:PDF_Ta}).

For $\sigma^2=2\mu$, as occurs for the occupation time in an interval, no stationary state is reached. From Eq.~\eqref{sol2},
\begin{eqnarray*}
    \tilde{Q}(p,s|x_{0})=\left\{ \begin{array}{cc}
\frac{1}{s+p}\left[1+\frac{p}{s+\sqrt{s(s+p)}}\left(\frac{x_{0}}{a}\right)^{\frac{1}{\sigma}\sqrt{2(s+p)}}\right], & x_{0}\in(0,a]\\
\frac{1}{s}\left[1-\frac{p}{s+p+\sqrt{s(s+p)}}\left(\frac{a}{x_{0}}\right)^{\frac{1}{\sigma}\sqrt{2s}}\right], & x_{0}>a
\end{array}\right. .
\end{eqnarray*}
Taking $s\to 0$ and $p\to 0$ keeping the value of $s/p$ arbitrary, which means large $T_a$ and $t$, we find
\begin{eqnarray*}
    \tilde{Q}(p,s|x_{0})\underset{s,p\to0}{\approx}\frac{1}{\sqrt{s(s+p)}}.
\end{eqnarray*}
Performing the double Laplace inversion, we find that the limiting PDF of the occupation time obeys the arcsine law regardless of the value of $x_0$, which is consistent with the results for the first and second moments.
\begin{eqnarray}
   P(T_{a},t|x_0)\underset{T_{a},t\to\infty}{\approx}\frac{1}{\pi\sqrt{T_{a}(t-T_{a})}}.
   \label{arcsine}
\end{eqnarray}
Again, this is the result corresponding to the half occupation time of a BM. For finite $t$, the PDF of $T_a$ is known in closed form: $T_a(t)/t$ has the
PDF of the fraction of time spent below $\ln(a/x_0)$ by $\sigma W(u)-r\sigma^2u$,
given in Ref.~\cite{Takacs1996} (see also
Refs.~\cite{Akahori1995,Dassios1995,Pechtl1999}) with
$\alpha=\ln(a/x_0)/(\sigma\sqrt{t})$ and $m=-r\sigma\sqrt{t}$; for $r=0$ it
reduces to L\'evy's result~\cite{Levy39}, whose $t\to\infty$ limit is Eq.~\eqref{arcsine}.

A particularly striking feature revealed by our analysis of the occupation time $T_a(t)$ is the emergence of a sharp transition in the ergodic properties governed by the coefficient $r$. As illustrated in Fig.~\ref{fig:EB_Ta}, the EB parameter undergoes an abrupt transition across the critical noise threshold $\sigma^2 = 2\mu$, adhering to the piecewise form:
\begin{equation}
\mathrm{EB}_a=\begin{cases}
0, & \sigma^2>2\mu\ \text{(ergodic)},\\
1/2, & \sigma^2=2\mu\ \text{(arcsine law)},\\
>0, & \sigma^2<2\mu\ \text{(saturation, memory of $x_0$)}.
\end{cases}
\end{equation}

The physical origin of this sharp transition lies in how the sign of $r$ determines whether trajectories are asymptotically trapped inside or permanently expelled from the domain $(0,a]$. In the noise-dominated regime ($\sigma^2 > 2\mu$), $r$ is strictly positive. The explicit trajectory solution \eqref{xt} dictates that all realizations are driven toward the origin $x \to 0^+$ as $t \to \infty$. Late-time excursions above the threshold $x=a$ become exponentially suppressed, forcing every trajectory to spend virtually its entire duration inside $(0,a]$. Consequently, the mean occupation time scales linearly with measurement time, $\langle T_a(t) \rangle \sim t$, while relative fluctuations across realizations vanish in the long time limit. The occupation time distribution collapses into a Dirac delta function, $P(T_a,t) \approx \delta(T_a - t)$, which restores complete equivalence between ensemble and time averages, so that $T_a$ is ergodic ($\text{EB}_a = 0$). 

Conversely, in the drift-dominated regime ($\sigma^2 < 2\mu$), the effective drift is strictly positive, driving trajectories exponentially fast toward $+\infty$. The walker permanently escapes the region $(0,a]$ after a finite elapsed time, causing the accumulation of occupation time to halt. As a result, $T_a(t)$ saturates into a trajectory-dependent finite random variable. Because this random variable fluctuates significantly across realizations and retains a non-decaying memory of the initial position $x_0$, its relative variance remains strictly positive. This establishes a saturation regime characterized by a non-zero $\text{EB}_a$ parameter and stationary PDF. In this regime, stationarity is not a signature of ergodicity, but rather a direct reflection of permanent trajectory saturation.

At the critical case $\sigma^2 = 2\mu$, $T_a(t)$ is governed by the arcsine law. This restores non-stationary temporal scaling and yields a universal ergodicity breaking parameter $\text{EB}_a = 1/2$ that is completely independent of both the threshold location $a$ and the initial position $x_0$. Ultimately, this transition demonstrates that multiplicative noise acts as a sensitive control parameter capable of abruptly switching the system from persistent non-ergodicity ($\text{EB}_a > 0$) to ergodic behavior ($\text{EB}_a = 0$).

\section{Time averages of general observables}
\label{sec:general}

The occupation times $T_{ab}$ and $T_a$ are particular cases of the
functional $Z(t)$ defined in Eq.~\eqref{Z}
corresponding to the observables $\mathcal{O}[x]=\mathds{1}_{[a,b]}(x)$ and $\mathcal{O}[x]=\mathds{1}_{[0,a]}(x)$, respectively. In
this section we show that the main features found in Secs.~\ref{sec:interval} and~\ref{sec:threshold}, such as
the $t^{1/2}$ growth of $\langle T_{ab}(t) \rangle $ with $\textrm{EB}_{ab}=\pi/2-1$, the arcsine law with EB$_a=1/2$ at $\sigma^2=2\mu$, the saturation of $Z(t)$ for $\sigma^2\neq2\mu$, and the structure of the dependence on $x_0$, are shared by broad classes of
observables $\mathcal{O}[x]$.

The forward
Fokker--Planck equation associated with Eq.~\eqref{le},
$\partial_tP=-\partial_x(\mu xP)+\frac{\sigma^2}{2}\partial_x^2(x^2P)$,
admits the zero-flux stationary solution $P_{\text{st}}(x)\propto x^{-1-2r}$, which
is non-normalizable for every $r$. From the log-normal propagator
\begin{equation}
P(x,t|x_0)=\frac{1}{x\sqrt{2\pi\sigma^2t}}
\exp\left\{-\frac{\left[\ln(x/x_0)+r\sigma^2t\right]^2}{2\sigma^2t}\right\},
\label{eq:propagator}
\end{equation}
which is the solution of the Fokker--Planck equation of the GBM under the initial condition $P(x,0|x_0)=\delta(x-x_0)$, one finds, in the long time limit,
$$P(x,t\vert{}x_0) \underset{t \to \infty}{\approx} \frac{x_0^r}{\sqrt{2\pi \sigma^2 t}} \, e^{-\frac{r^2 \sigma^2 t}{2}} \, x^{-(r+1)}.$$
In general, the ensemble average of a generic observable is
\begin{eqnarray}
    \left\langle \mathcal{O}[x(t)]\right\rangle =\int^{\infty}_{0}\mathcal{O}[x]P(x,t|x_{0})dx\underset{t\to\infty}{\approx}\frac{x^{r}_{0}}{\sqrt{2\pi\sigma^{2}t}}e^{-\frac{r^{2}\sigma^{2}t}{2}}M_{\mathcal{O}}
    \label{mo}
\end{eqnarray}
if $M_{\mathcal{O}}=\int^{\infty}_{0}\frac{\mathcal{O}[x]}{x^{1+r}}dx<\infty$. For $\sigma^2=2\mu$, that is to say $r=0$, $\lim_{t\to\infty}\sqrt{2\pi\sigma^2t}P(x,t|x_0)=1/x$, in agreement with Ref.~\cite{Giordano2023}, where the same density
was obtained for the driftless GBM in the Stratonovich interpretation. Consequently, the GBM has an infinite invariant density for $\sigma^2=2\mu$, that is, 
for a fixed $x$, $P(x,t|x_0)$ decays as a power law in time, and there exists an $\mathcal{I}(x)$ which is time-independent, non-normalizable, and stationary such that $\mathcal{I}(x) = \lim_{t\to\infty} \psi(t)P(x,t)$, where $\psi(t)$ grows algebraically.
For $\sigma^2=2\mu$ the invariant density is $\mathcal{I}(x)=1/x$. Accordingly, no
infinite invariant density in the sense of infinite ergodic theory exists for
$\sigma^2\neq2\mu$: the process is transient, the non-normalizable solution
$x^{-1-2r}$ is an invariant measure but does not control time averages. Hence, we need to deal with the cases $\sigma^2=2\mu$ and $\sigma^2\neq2\mu$ separately.

\subsection{Critical regime $\sigma^2=2\mu$}
In this regime the infinite invariant density is $\mathcal{I}(x)=1/x$ and the propagator, for fixed $x$, behaves as $P(x,t|x_{0})\underset{t\to\infty}{\approx}1/(x\sqrt{2\pi\sigma^{2}t})$ in the long time limit. Then, for any observable integrable with respect to the infinite invariant density the Darling--Kac theorem is satisfied \cite{Darling_1957}. As a result, the normalized variable $Z(t)/\langle Z(t)\rangle = \overline{\mathcal{O}}/\left\langle \overline{\mathcal{O}}\right\rangle $ converges in distribution to a Mittag-Leffler
random variable of index $1/2$ (i.e., the half Gaussian distribution) and unit mean. Furthermore, from Eqs.~\eqref{meno} and \eqref{Z}
\begin{eqnarray}
    \left\langle Z(t)\right\rangle =\int^{t}_{0}d\tau\int\mathcal{O}[x]P(x,\tau|x_{0})dx\underset{t\to\infty}{\approx}\sqrt{\frac{2t}{\pi\sigma^{2}}}\int^{\infty}_{0}\frac{\mathcal{O}[x]}{x}dx\sim t^{1/2}
       \label{Z2}
\end{eqnarray}
and
\begin{eqnarray}
    \lim_{t\to\infty}\frac{\left\langle \overline{\mathcal{O}}\right\rangle }{\left\langle \mathcal{O}\right\rangle }=2
\end{eqnarray}
just like for BM \cite{LeBa19}. With this we see that a particular example of observable integrable with respect to $\mathcal{I}(x)=1/x$ is $\mathds{1}_{[a,b]}(x)$, which corresponds to the functional $T_{ab}(t)$. From Eq.~\eqref{Z2} we get $\left\langle T_{ab}(t)\right\rangle=\sqrt{\frac{2t}{\pi\sigma^{2}}}\ln\left(\frac{b}{a}\right)$, which coincides with Eqs.~\eqref{Tab1}, \eqref{Tab2} and \eqref{Tab3}.

Next, we analyze the case where we assume that the observable is not integrable with respect to $\mathcal{I}(x)=1/x$ but it is finite at both boundaries. Suppose that $\lim_{x\to 0}\mathcal{O}[x]= \mathcal{O}_0$ and $\lim_{x\to \infty}\mathcal{O}[x]= \mathcal{O}_\infty$, with $\mathcal{O}[x]$ bounded.
 Setting $r=0$ into Eq.~\eqref{eq:propagator} and using Eq.~\eqref{meno},
the ensemble average can be written exactly as
\begin{equation*}
\langle \mathcal{O}[x(t)]\rangle=\int_{-\infty}^{\infty}\frac{dz}{\sqrt{2\pi}}\,
e^{-z^2/2}\,\mathcal{O}\!\left[x_0e^{\sigma\sqrt{t}\,z}\right].
\end{equation*}
For $t\to\infty$ the argument of $\mathcal{O}\left[x_0e^{\sigma\sqrt{t}\,z}\right]$ tends to $0$ for $z<0$ and to $\infty$
for $z>0$, so that,
\begin{eqnarray}
    \lim_{t\to\infty}\langle\mathcal{O}[x(t)]\rangle=\frac{\mathcal{O}_{0}}{\sqrt{2\pi}}\int^{0}_{-\infty}e^{-z^{2}/2}dz+\frac{\mathcal{O}_{\infty}}{\sqrt{2\pi}}\int^{\infty}_{0}e^{-z^{2}/2}dz=\frac{\mathcal{O}_{0}+\mathcal{O}_{\infty}}{2}
\end{eqnarray}
independently of the details of
$\mathcal{O}$ and of $x_0$. The full statistics of $\overline{\mathcal{O}}$ follows from the Feynman--Kac equation,
as for $T_a$ in Sec.~\ref{sec:threshold}. 

Consider first the piecewise observable
\begin{eqnarray}
    \mathcal{O}_{p}[x]=\left\{ \begin{array}{cc}
\mathcal{O}_{0}, & x<c\\
\mathcal{O}_{\infty}, & x>c,
\end{array}\right.
\end{eqnarray}
where $c>0$ is some constant. The characteristic function $ Q(p,t|x_0)$ of the functional $Z_p(t)=\int_0^t\mathcal{O}_{p}[x(t')]dt'$, defined as
$Q(p,t|x_{0})=\left\langle e^{-pZ_{p}(t)}\right\rangle =\int^{\infty}_{0}e^{-pZ_{p}}P(Z_{p},t)dZ_{p}$, obeys the Feynman--Kac equation \eqref{ode} or \eqref{ode2} in the Laplace space for time
\begin{eqnarray}
    s\tilde{Q}(p,s|y)-1=\frac{\sigma^{2}}{2}\frac{d^{2}\tilde{Q}(p,s|y)}{dy^{2}}-p\mathcal{O}_{p}[y]\tilde{Q}(p,s|y),
    \label{ode3}
\end{eqnarray}
where we have introduced the new variable $y=\ln(x_0/c)$, with $\mathcal{O}_{p}[y]=\mathcal{O}_{0}$ for $y<0$ and $\mathcal{O}_{p}[y]=\mathcal{O}_{\infty}$ for $y>0$.
Solving Eq.~\eqref{ode3} under the boundary conditions $\tilde{Q}(p,s|y\to\pm\infty)<\infty$ and the matching conditions at $y=0$ we find
\begin{eqnarray}
    \tilde{Q}(p,s|x_{0})\underset{s,p\to0}{\approx}\frac{1}{\sqrt{(s+p\mathcal{O}_{0})(s+p\mathcal{O}_{\infty})}}
    \label{lag}
\end{eqnarray}
in the limit of small $s$ and $p$ but with $p/s$ fixed. Note that in this limit the solution loses the dependence on $x_0$ so the value of $c$ is irrelevant. Then, we expect Eq.~\eqref{lag} to be valid for any observable satisfying $\lim_{x\to 0}\mathcal{O}[x]= \mathcal{O}_0$ and $\lim_{x\to \infty}\mathcal{O}[x]= \mathcal{O}_\infty$. 

\begin{figure}
    \centering
    \includegraphics[width=0.8\linewidth]{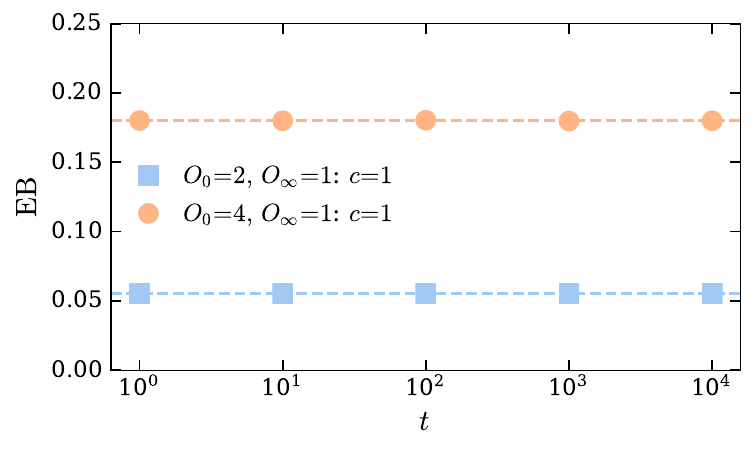}
    \caption{Ergodicity breaking parameter $\mathrm{EB}$ as a function of measurement
    time $t$ for the critical regime ($r=0$, $\mu=\sigma^2/2=0.125$) with $x_0=1$, $\sigma=0.5$.  The observable is
    piecewise $\mathcal{O}(x)=\mathcal{O}_0$ for $x<c$ and
    $\mathcal{O}(x)=\mathcal{O}_\infty$ for $x>c$, with $c=1$.
    Two parameter sets are shown:
    $(\mathcal{O}_0,\mathcal{O}_\infty)=(2,1)$ (squares) and
    $(\mathcal{O}_0,\mathcal{O}_\infty)=(4,1)$ (circles).
    Dashed lines are the theoretical predictions
    $\mathrm{EB}=(\mathcal{O}_\infty-\mathcal{O}_0)^2/[2(\mathcal{O}_\infty+\mathcal{O}_0)^2]$
    given by Eq.~\eqref{eq:EB_arcsine}.}
    \label{fig:EB_obs}
\end{figure}

Performing the double inverse Laplace transform with respect to $s$ and $p$, we obtain the limiting PDF of $Z(t)$
\begin{eqnarray}
    P(Z,t)\underset{Z,t\to\infty}{\approx}\frac{1}{\pi\sqrt{(Z-t\mathcal{O}_{0})(t\mathcal{O}_{\infty}-Z)}}
    \label{pzt}
\end{eqnarray}
or alternatively, the PDF for the time-averaged observable
\begin{eqnarray}
    P(\overline{\mathcal{O}},t)\underset{t\to\infty}{\approx}\frac{1}{\pi\sqrt{(\overline{\mathcal{O}}-\mathcal{O}_{0})(\mathcal{O}_{\infty}-\overline{\mathcal{O}})}}
\end{eqnarray}
which are generalized arcsine distributions. From Eq.~\eqref{lag} and taking the derivatives with respect to $p$ as in Eq.~\eqref{moments}
we can easily compute the first two moments and EB. We readily obtain $\langle Z (t)\rangle=(\mathcal{O}_0+\mathcal{O}_\infty)\,t/2$ and
$\langle Z(t)^2\rangle=[3(\mathcal{O}_0^2+\mathcal{O}_\infty^2)+2\mathcal{O}_0\mathcal{O}_\infty]\,t^2/8$, so that, for
$\mathcal{O}_0+\mathcal{O}_\infty\neq0$,
\begin{equation}
\mathrm{EB}=\frac{(\mathcal{O}_\infty-\mathcal{O}_0)^2}{2(\mathcal{O}_\infty+\mathcal{O}_0)^2}.
\label{eq:EB_arcsine}
\end{equation}
For the specific case of $\mathcal{O}[x]=\mathds{1}_{[0,a]}(x)$, i.e., $Z=T_a$, one has $\mathcal{O}_0=1$ and $\mathcal{O}_\infty=0$, and Eq.~\eqref{pzt} reproduces Eq.~\eqref{arcsine}. Interestingly, observables with $\mathcal{O}_\infty=\mathcal{O}_0\neq0$ are ergodic.
Finally, observables that diverge at one of the
boundaries, such as $\mathcal{O}[x]=x^\kappa$ with $\kappa\neq0$, belong to neither
class. In Fig.~\ref{fig:EB_obs} we have plotted the EB parameter for different piecewise observables as a function of the measurement time, and we have found a very good agreement between numerical simulations and the analytic predictions.

\subsection{Transient regime $\sigma^2 \neq 2\mu$}
In contrast with the critical case ($\sigma^2 = 2\mu$), for $\sigma^2 \neq 2\mu$ the process $y=\ln x$ is a
Brownian motion with non-zero drift, and therefore transient, i.e., $x\to0$ for $\sigma^2 > 2\mu$ and
$x\to\infty$ for $\sigma^2 < 2\mu$. We refer to the corresponding boundary as the
attracting one, and to the opposite boundary as the repelling one. The
long-time statistics of time averages is then not governed by an infinite
invariant density, but by the form in which trajectories approach the
attracting boundary.
For a recurrent process, such as
GBM at $\sigma^2 = 2\mu$, $Z(t)$ increases with the observation time as $t^{1/2}$ for any integrable observable. 
Since for $\sigma^2 \neq 2\mu$ the process is transient instead, the walker visits any compact
subset of $x\in(0,\infty)$ during a finite observation time, however large $t$ is, so that
\begin{equation}
\lim_{t\to\infty}Z(t)=\int_0^\infty \mathcal{O}[x(\tau)]\,d\tau\equiv Z_\infty<\infty
\label{eq:Zinf}
\end{equation}
may be a finite random variable. The occupation times $T_{ab}(\infty)$ for $\sigma^2 \neq 2\mu$ and
$T_a(\infty)$ for $\sigma^2 < 2\mu$, whose stationary PDFs were obtained in Secs.~\ref{sec:interval} and
\ref{sec:threshold}, are particular examples. Let $\Phi(p|x_0)$ be the generating function of $Z_\infty$, i.e., the Laplace transform of its PDF, $P_s(Z|x_0)$. Then,
$\Phi(p|x_0)=\langle e^{-pZ_\infty}\rangle$ follows from Eq.~\eqref{FK0}, as the limit
$\Phi(p|x_0)=\lim_{s\to0}s\tilde Q(p,s|x_0)$. Taking the Laplace transform of Eq.~\eqref{FK0} in time, multiplying Eq.~\eqref{ode} by $s$ and
letting $s\to0$, one finds that $\Phi(p|x_0)$ obeys the stationary Feynman--Kac
equation
\begin{equation}
\frac{\sigma^2x_0^2}{2}\frac{d^2\Phi(p|x_0)}{dx_0^2}+\mu x_0\frac{d\Phi(p|x_0)}{dx_0}
=p\mathcal{O}[x_0]\,\Phi (p|x_0),
\label{eq:stationaryFK}
\end{equation}
with $\Phi(p|x_0\to 0,\infty)<\infty$. For
$\mathcal{O}[x]=\mathds{1}_{[a,b]}(x)$ and $\mathcal{O}[x]=\mathds{1}_{[0,a]}(x)$, Eq.~(\ref{eq:stationaryFK})
yields Eqs.~\eqref{ps1}--\eqref{ps2} and \eqref{psp}, respectively.
For a general observable, Eq.~(\ref{eq:stationaryFK}) cannot be solved in
closed form. The hierarchy equation for moments
$M_n(x_0)=\langle Z_\infty^n\rangle$, however, can always be obtained.
Inserting $\Phi(p|x_0)=\sum_{n\geq0}(-p)^nM_n(x_0)/n!$ into Eq.~(\ref{eq:stationaryFK})
\begin{equation}
\frac{\sigma^2x_0^2}{2}\frac{d^2M_n}{dx_0^2}+\mu x_0\frac{dM_n}{dx_0}
=-n\,\mathcal{O}[x_0]\,M_{n-1}(x_0),\qquad M_0=1 .
\label{eq:hierarchy}
\end{equation}
Since it contains no term proportional to $M_n$, for each $n$ it is a first-order
linear equation for $dM_n/dx_0$. In terms of $y_0=\ln x_0$ it reads
$d[e^{-2ry_0}\,dM_n/dy_0]/dy_0=-(2n/\sigma^2)\,e^{-2ry_0}\,\mathcal{O}\,M_{n-1}$, and
can be integrated twice. Requiring $M_n$ ($n\geq1$) to vanish at the
attracting boundary, since a walker starting there accumulates no time, and to
be bounded at the repelling one, we obtain
\begin{equation}
M_{n}(x_{0})=\frac{2n}{\sigma^{2}}\int^{x_{0}}_{x_{{\rm A}}}dx'\,x'^{\,2r-1}\int^{x_{{\rm R}}}_{x'}x^{-2r-1}\,\mathcal{O}[x]\,M_{n-1}(x)dx,
\label{eq:Kac_moments}
\end{equation}
where $x_{\rm A}$ and $x_{\rm R}$ denote the attracting and repelling
boundaries, i.e., $x_{\rm A}=0$ and $x_{\rm R}=\infty$ for $\sigma^2 > 2\mu$, and
$x_{\rm A}=\infty$ and $x_{\rm R}=0$ for $\sigma^2 < 2\mu$. For instance, for
$\mathcal{O}[x]=\mathds{1}_{[a,b]}(x)$, $\sigma^2 > 2\mu$, $n=1$ and $x_0\leq a$, Eq.~(\ref{eq:Kac_moments})
gives
$\langle T_{ab}\rangle=[(x_0/a)^{2r}-(x_0/b)^{2r}]/[2(\sigma r)^2]$, in
agreement with Eq.~\eqref{Tab1}. Setting $n=2$ in Eq.~\eqref{eq:Kac_moments} one recovers the results of
Eqs.~\eqref{Tab1}--\eqref{eab3} for $\sigma^2 \neq 2\mu$ and, for $\mathcal{O}[x]=\mathds{1}_{[0,a]}(x)$ and $\sigma^2 < 2\mu$, those of
Eqs.~\eqref{Taq}--\eqref{ea2}.

It is interesting to analyze now the conditions for the existence of a finite value of $\left\langle Z_{\infty}\right\rangle $. From Eq.~\eqref{eq:Zinf},
\begin{equation}
\langle Z_\infty\rangle=\int_0^\infty\langle \mathcal{O}[x(t)]\rangle\,dt
=\int_0^\infty \mathcal{O}[x]\,\rho(x|x_0)\,dx
\label{Zinf2}
\end{equation}
where $\rho(x|x_0)=\int_0^\infty P(x,t|x_0)\,dt$. As we show below, the integrability conditions are:
\begin{equation}
\int_0^c\mathcal{O}[x]\,\frac{dx}{x}<\infty\quad(r>0),\qquad
\int_c^\infty \mathcal{O}[x]\,\frac{dx}{x}<\infty\quad(r<0),
\label{C1}
\end{equation}
and
\begin{equation}
\int_c^\infty \mathcal{O}[x]\,x^{-2r}\,\frac{dx}{x}<\infty\quad(r>0),\qquad
\int_0^c\mathcal{O}[x]\,x^{2|r|}\,\frac{dx}{x}<\infty\quad(r<0),
\label{C2}
\end{equation}
for any $c>0$ (see Appendix~\ref{app:integrability} for a detailed derivation).
These conditions account for the different behavior of the two occupation
times studied in Secs.~\ref{sec:interval} and~\ref{sec:threshold}. 

For $\mathcal{O}[x]=\mathds{1}_{[a,b]}(x)$ with
$0<a<b<\infty$, 
Eqs.~(\ref{C1}) and (\ref{C2}) hold for any $\sigma^2 \neq 2\mu$. The mean occupation time in an interval in the long time limit follows from
Eq.~\eqref{Zinf2}.
Performing the integral $\left\langle T_{ab}(\infty)\right\rangle =\int_{a}^{b}\rho(x|x_{0})dx$ for the different cases given in Eqs.~\eqref{eq:rhomas} and \eqref{eq:rhomen} one immediately recovers Eqs. \eqref{Tab1}, \eqref{Tab2} and \eqref{Tab3}.

For $\mathcal{O}[x]=\mathds{1}_{[0,a]}(x)$ the situation depends
on the sign of $r$. For $\sigma^2 > 2\mu$ the attracting boundary $x=0$ belongs to the
support of the observable, $\int_0^{\min(a,c)}\mathds{1}_{[0,a]}(x)\,dx/x$ diverges, and Eq.~(\ref{C1}) is
violated: $T_a(\infty)=\infty$, consistently with $T_a\simeq t$ found in
Sec.~\ref{sec:threshold}. For $\sigma^2 < 2\mu$ both conditions, Eqs.~(\ref{C1}) and \eqref{C2}, hold, so that $T_a(\infty)$
is finite, with finite moments. Performing the integral $\left\langle T_{a}(\infty)\right\rangle =\int_{0}^{a}\rho(x|x_{0})dx$ using Eqs.~\eqref{eq:rhomas} and \eqref{eq:rhomen} one recovers Eqs. \eqref{Taq}
 and \eqref{Taq2}.

Finally, let us find the characteristic time scale of the decay towards the stationary state for both occupation times.
For $\sigma^2 \neq 2\mu$ the propagator
(\ref{eq:propagator}) decays as
\begin{equation}
P(x,t|x_0)\simeq\frac{x_0^{\,r}\,x^{-1-r}}{\sqrt{2\pi\sigma^2t}}\,
e^{-r^2\sigma^2t/2}.
\label{eq:Plong}
\end{equation}
Since
$\langle T_{ab}(\infty)\rangle-\langle T_{ab}(t)\rangle
=\int_t^\infty\mathrm{Prob}[a\leq x(\tau)\leq b]\,d\tau$, one finds
\begin{equation}
\langle T_{ab}(\infty)\rangle-\langle T_{ab}(t)\rangle\simeq
\frac{2}{r^3\sigma^2}\left[\left(\frac{x_0}{a}\right)^{r}
-\left(\frac{x_0}{b}\right)^{r}\right]
\frac{e^{-r^2\sigma^2t/2}}{\sqrt{2\pi\sigma^2t}},
\label{eq:relax}
\end{equation}
and the result for $T_a$ with $\sigma^2 < 2\mu$ follows by letting $a\to0$ and replacing
$b$ by $a$. From Eq.~\eqref{eq:relax} we see that the stationary state is reached after times of order
$1/(r^2\sigma^2)$, the same scale that governs the tail of
$P_s(T_a|x_0)$ in Eq.~\eqref{Psta}. This time scale diverges as $r\to0$, where
stationarity is replaced by the $t^{1/2}$ growth of $T_{ab}$ and the arcsine law
of $T_a$.

\section{Discussion}
\label{sec:discussion}
BM is recurrent: the occupation time $T_{ab}$ grows without bound, the memory of the initial condition $x_0$ is erased at long times, and the EB parameter takes universal values. Multiplicative noise preserves this picture only at the critical point $\sigma^2=2\mu$. For $\sigma^2\neq2\mu$, trajectories are transient and are eventually attracted towards $x=0$ or $x=\infty$, and the long-time behavior of an occupation time is decided by whether this attracting boundary belongs to the region where the observable is non-zero. When it does not, as for $T_{ab}$ and for $T_a$ with $\sigma^2<2\mu$, the occupation time saturates into a finite random variable with an EB parameter that depends on $x_0$, as discussed in Secs.~\ref{sec:interval} and~\ref{sec:threshold}; when it does, as we have seen for $T_a$ with $\sigma^2>2\mu$, $T_a\to t$ and $\mathrm{EB}_a=0$. The saturation regime is reached after times of order $1/(r^2\sigma^2)$ [Eq.~\eqref{eq:relax}], a time scale that diverges at the critical point.

The results in Sec.~\ref{sec:general} show that the different behavior of the two occupation times at the critical point is not specific to indicator observables, but follows from the infinite invariant density $1/x$, which exists only for $\sigma^2=2\mu$. Observables integrable with respect to it, such as $\mathds{1}_{[a,b]}$, obey Darling--Kac statistics with $\mathrm{EB}=\pi/2-1$, whereas bounded observables with finite limits at $x\to0$ and $x\to\infty$, such as $\mathds{1}_{[0,a]}$, obey a generalized arcsine law. For $\sigma^2 \neq 2\mu$, the non-normalizable stationary solution $x^{-1-2r}$ of the Fokker--Planck equation does not control time averages; the relevant object is the mean occupation density $\rho(x|x_0)$ [Eqs.~\eqref{eq:rhomas} and \eqref{eq:rhomen}], which determines, through Eqs.~\eqref{C1} and \eqref{C2}, whether a time-averaged observable saturates.

\section{Conclusions}
\label{sec:conclusions}

In summary, we have provided a unified analysis of the occupation-time
statistics and ergodic properties  of GBM, for both the occupation time
$T_{ab}$ of an interval and the time $T_a$ spent below a threshold. Solving the
Feynman--Kac equations, we rederived the double-Laplace generating functions,
which are equivalent to known results for drifted Brownian motion, and used
them to obtain the long-time moments, the EB parameters and the stationary
laws across all regimes defined by the interplay between the drift ($\mu$) and the noise strength ($\sigma$) parameters.

We have seen that at the critical point $\sigma^2=2\mu$, $T_{ab}$ grows as $t^{1/2}$ with
the universal value $\mathrm{EB}=\pi/2-1$ and a half Gaussian distribution, while
$T_a$ obeys the arcsine law with $\mathrm{EB}_a=1/2$, both independently of
$x_0$. For $\sigma^2\neq2\mu$, $T_{ab}$ saturates into a finite random variable
whose EB parameter retains, in general, a memory of $x_0$, and whose stationary distribution
decays exponentially with a rate $k_c$ that coincides with the critical point of
the dynamical phase transition of drifted Brownian motion. The occupation time
$T_a$ displays a transition in its ergodic properties at $\sigma^2=2\mu$, from
ergodic behavior ($\mathrm{EB}_a=0$) for $\sigma^2>2\mu$, induced by the attraction
of trajectories towards $x=0$, to a saturation regime with $\mathrm{EB}_a(x_0)>0$
and a stationary distribution decaying as $T_a^{-3/2}e^{-r^2\sigma^2T_a/2}$ for
$\sigma^2<2\mu$.

Finally, we have shown that these results are particular cases of time averages of arbitrary observables $\mathcal{O}[x]$.
At $\sigma^2=2\mu$, integrability must be understood with respect to the
infinite invariant density $1/x$: observables with
$\int_0^\infty\mathcal{O}[x]\,dx/x<\infty$ obey Darling--Kac statistics with the
universal value $\mathrm{EB}=\pi/2-1$, whereas observables with finite limits at
$x\to0$ and $x\to\infty$ obey a generalized arcsine law with the EB parameter of
Eq.~\eqref{eq:EB_arcsine}. For $\sigma^2\neq2\mu$, the moments of the
time-integrated observable follow from the stationary Feynman--Kac equation
[Eq.~\eqref{eq:Kac_moments}], and the mean occupation density determines
whether it saturates [Eq.~\eqref{C1}].
Natural extensions of this work include examining the interplay of multiplicative noise with stochastic resetting, absorbing boundaries, or time-dependent drift parameters.

\section*{Acknowledgements}
The authors acknowledge the financial support of the Ministerio de Ciencia e Innovaci\'on (Spanish government) under
Grant No. PID2021-122893NB-C22.

\appendix

\section{Derivation of Eq.~\eqref{Q}}\label{app:deriv_Q}

The Feynman--Kac equation for the occupation time in an interval is obtained from Eq.~\eqref{FK0} and Eq.~\eqref{eq:Tab} to give

\begin{eqnarray}
\frac{\partial Q(p,t|x_{0})}{\partial t}=\frac{\sigma^{2}x_{0}^{2}}{2}\frac{\partial^{2}Q(p,t|x_{0})}{\partial x_{0}^{2}}+\mu x_{0}\frac{\partial Q(p,t|x_{0})}{\partial x_{0}}-p\mathds{1}_{[a,b]}(x_{0})Q(p,t|x_{0}).
\label{FK}
\end{eqnarray}

To solve it, we need to consider separately the regions $x_0\in (0,a]$ (region I), $x_0\in [a,b]$ (region II) and $x_0\in [b,+\infty)$ (region III). In regions I and III we have to take into account that when the initial position $x_0$ is close to $0$ or $+\infty$ the characteristic function $\tilde{Q}(p,s|x_{0})$ cannot diverge, that is, $\tilde{Q}_{\rm{I}}(p,s|x_{0}\to 0^+)<\infty$ and $\tilde{Q}_{\rm{III}}(p,s|x_{0}\to +\infty)<\infty$. In addition, we need to impose continuity of $\tilde{Q}(p,s|x_{0})$ and its derivative at $x_0=a$ and $x_0=b$. From Eq.~\eqref{mgf0} the initial condition is $Q(p,t=0|x_{0})=1$. To solve Eq.~\eqref{FK} we introduce the Laplace transform with respect to $t$:
\begin{eqnarray}
    s\tilde{Q}(p,s|x_{0})-1=\frac{\sigma^{2}x_{0}^{2}}{2}\frac{d^{2}\tilde{Q}(p,s|x_{0})}{dx_{0}^{2}}+\mu x_{0}\frac{d^{}\tilde{Q}(p,s|x_{0})}{dx_{0}^{}}-p\mathds{1}_{[a,b]}(x_{0})\tilde{Q}(p,s|x_{0}).
    \label{ode}
\end{eqnarray}

The solution of Eq.~\eqref{ode} for region I reads
\begin{eqnarray}
\tilde{Q}_{\rm{I}}(p,s|x_{0})=\frac{1}{s}+A_{1}x_{0}^{m_{+}(s)}
    \label{s1}
\end{eqnarray}
where
\begin{eqnarray}
m_{\pm}(s)=\frac{\sigma^{2}-2\mu\pm\sqrt{\left(\sigma^{2}-2\mu\right)^{2}+8\sigma^{2}s}}{2\sigma^{2}}.
\label{mmm}
\end{eqnarray}
For region II we find
\begin{eqnarray}
\tilde{Q}_{\rm{II}}(p,s|x_{0})=\frac{1}{s+p}+B_{1}x_{0}^{m_{+}(s+p)}+B_{2}x_{0}^{m_{-}(s+p)}
    \label{s2}
\end{eqnarray}
and for region III
\begin{eqnarray}
\tilde{Q}_{\rm{III}}(p,s|x_{0})=\frac{1}{s}+C_{1}x_{0}^{m_{-}(s)},
    \label{s3}
\end{eqnarray}
where we have considered the boundary conditions at $x_0=0$ and $x_0=+\infty$. The integration constants $A_1$, $B_1$, $B_2$ and $C_1$ can be obtained by imposing the boundary conditions at $x_0=a$ and $x_0=b$. Solving the algebraic equations for these constants and plugging them into Eqs. \eqref{s1}, \eqref{s2} and \eqref{s3} we obtain Eq.~\eqref{Q}
\begin{eqnarray}
    \tilde{Q}(p,s|x_{0})=\left\{ \begin{array}{cc}
    \frac{1}{s}\left[1+\frac{p}{s+p}\frac{F_{1}(s,p)}{G(s,p)}x_{0}^{m_{+}(s)}\right], & x_{0}\in(0,a]\\
    \frac{1}{s+p}\left[1+\frac{p}{s}\frac{F_{2}(s,p)x_{0}^{m_{+}(s+p)}+F_{3}(s,p)x_{0}^{m_{-}(s+p)}}{G(s,p)}\right], & x_{0}\in[a,b]\\
    \frac{1}{s}\left[1+\frac{p}{s+p}\frac{F_{4}(s,p)}{G(s,p)}x_{0}^{m_{-}(s)}\right], & x_{0}\in[b,+\infty)
    \end{array}\right.
\end{eqnarray}
where we have defined
\begin{eqnarray*}
    F_{1}(s,p)&=&m_{-}(s)[m_{+}(s+p)-m_{-}(s+p)]a^{m_{-}(s+p)+m_{+}(s+p)-m_{+}(s)}\\
    &-&m_{+}(s+p)[m_{-}(s)-m_{-}(s+p)]a^{m_{+}(s+p)-m_{+}(s)}b^{m_{-}(s+p)}\\
    &+&m_{-}(s+p)[m_{-}(s)-m_{+}(s+p)]a^{m_{-}(s+p)-m_{+}(s)}b^{m_{+}(s+p)}
\end{eqnarray*}
\begin{eqnarray*}
    F_{2}(s,p)=m_{-}(s)[m_{+}(s)-m_{-}(s+p)]a^{m_{-}(s+p)}-m_{+}(s)[m_{-}(s)-m_{-}(s+p)]b^{m_{-}(s+p)}
\end{eqnarray*}
\begin{eqnarray*}
    F_{3}(s,p)=-m_{-}(s)[m_{+}(s)-m_{+}(s+p)]a^{m_{+}(s+p)}+m_{+}(s)[m_{-}(s)-m_{+}(s+p)]b^{m_{+}(s+p)}
\end{eqnarray*}
\begin{eqnarray*}
    F_{4}(s,p)&=&-m_{+}(s)[m_{+}(s+p)-m_{-}(s+p)]b^{m_{+}(s+p)+m_{-}(s+p)-m_{-}(s)}\\
    &+&m_{+}(s+p)[m_{+}(s)-m_{-}(s+p)]a^{m_{-}(s+p)}b^{m_{+}(s+p)-m_{-}(s)}\\
    &-&m_{-}(s+p)[m_{+}(s)-m_{+}(s+p)]a^{m_{+}(s+p)}b^{m_{-}(s+p)-m_{-}(s)}
\end{eqnarray*}

and
\begin{eqnarray*}
    G(s,p)&=&a^{m_{-}(s+p)}b^{m_{+}(s+p)}[m_{-}(s)-m_{+}(s+p)][m_{+}(s)-m_{-}(s+p)]\\
    &-&a^{m_{+}(s+p)}b^{m_{-}(s+p)}[m_{-}(s)-m_{-}(s+p)][m_{+}(s)-m_{+}(s+p)].
\end{eqnarray*}

\section{Derivation of Eq.~\eqref{ld}}
\label{app:ld}
Setting $\sigma^2=2\mu$ in Eq.~\eqref{mmm} we find, after imposing continuity of $\tilde{Q}(p,s|x_0)$ and its derivative at $x_0=a$ and $x_0=b$, the following system of algebraic equations for the constants $A_1$, $B_1$, $B_2$ and $C_1$
\begin{eqnarray*}
    A_{1}&=&\sqrt{1+\frac{p}{s}}e^{-\sqrt{\frac{s}{\mu}}\ln(a)}\left[B_{1}e^{\sqrt{\frac{s+p}{\mu}}\ln(a)}-B_{2}e^{-\sqrt{\frac{s+p}{\mu}}\ln(a)}\right]\\
    C_{1}&=&-\sqrt{1+\frac{p}{s}}e^{\sqrt{\frac{s}{\mu}}\ln(b)}\left[B_{1}e^{\sqrt{\frac{s+p}{\mu}}\ln(b)}-B_{2}e^{-\sqrt{\frac{s+p}{\mu}}\ln(b)}\right]\\
    \frac{p}{s(s+p)}&=&B_{1}e^{\sqrt{\frac{s+p}{\mu}}\ln(a)}\left(1-\sqrt{1+\frac{p}{s}}\right)+B_{2}e^{-\sqrt{\frac{s+p}{\mu}}\ln(a)}\left(1+\sqrt{1+\frac{p}{s}}\right)\\
    \frac{p}{s(s+p)}&=&B_{1}e^{\sqrt{\frac{s+p}{\mu}}\ln(b)}\left(1+\sqrt{1+\frac{p}{s}}\right)+B_{2}e^{-\sqrt{\frac{s+p}{\mu}}\ln(b)}\left(1-\sqrt{1+\frac{p}{s}}\right).
\end{eqnarray*}
After solving the system of equations we need to perform the double Laplace inversion with respect to $s$ and $p$. Since it is not possible to do it exactly, we have to consider limit situations. To find the limiting distribution (both $T_{ab}$ and $t$ large) we consider small $s$ and $p$ but comparable. Performing the series expansions into the solutions for the integration constants and inserting them into Eqs.~\eqref{s1}, \eqref{s2} and \eqref{s3} we finally obtain
\begin{eqnarray}
    \tilde{Q}_{\textrm{I}}(p,s|x_{0})=\tilde{Q}_{\textrm{II}}(p,s|x_{0})=\tilde{Q}_{\textrm{III}}(p,s|x_{0})\approx\frac{2}{\sqrt{s}\left[2\sqrt{s}+(p+2s)\frac{\ln(b/a)}{\sqrt{\mu}}\right]}.
\end{eqnarray}
Computing now the double Laplace inversion we find Eq.~\eqref{ld}.

\section{Derivation of Eqs.~\eqref{eq:tail_kc} and \eqref{eq:A_x0}}
\label{app:tail}

We want to find the behavior of $P_s(T_{ab}|x_0)$ at large $T_{ab}$. To do this we need to perform the Laplace inversion of Eqs.~\eqref{ps1} and \eqref{ps2} 
using the Bromwich formula,
\begin{equation}
P_s(T_{ab}|x_0)=\frac{1}{2\pi i}\int_{c-i\infty}^{c+i\infty}
e^{pT_{ab}}\,P_s(p|x_0)\,dp ,
\label{eq:app_Bromwich}
\end{equation}
where the integration line lies to the right of all the singularities of
$P_s(p|x_0)$. For large $T_{ab}$, the factor $e^{pT_{ab}}$ is exponentially
small when $\mathrm{Re}\,p<0$, which suggests shifting the integration line to
the left. Each time the line crosses a pole $p_n$ of $P_s(p|x_0)$, the residue
theorem adds a contribution $e^{p_nT_{ab}}\,\mathrm{Res}_{p=p_n}P_s(p|x_0)$,
while the integral along the shifted line is smaller than any of these terms.
Therefore, if the singularity of $P_s(p|x_0)$ closest to the origin is a simple
pole located at $p=-k_c<0$,
\begin{equation}
P_s(T_{ab}|x_0)\simeq A(x_0)\,e^{-k_cT_{ab}},\qquad
A(x_0)=\mathrm{Res}_{p=-k_c}P_s(p|x_0) .
\label{eq:app_residue}
\end{equation}
Equivalently, 
$P_s(-k|x_0)=\int_0^\infty e^{kT_{ab}}P_s(T_{ab}|x_0)\,dT_{ab}$ is finite for
$k<k_c$ and diverges as $A(x_0)/(k_c-k)$ when $k\to k_c$. The calculation thus
reduces to two steps: locating the pole of $P_s(p|x_0)$ closest to the origin,
which gives $k_c$, and computing its residue, which gives $A(x_0)$. We
consider $r>0$ and Eq.~\eqref{ps1}; the case $r<0$ follows in the same way from
Eq.~\eqref{ps2}.

Since Eqs.~\eqref{ps1} are ratios, their singularities are the zeros of
the common denominator. In addition, the square root $\sqrt{2p+r^2\sigma^2}$
could produce a branch point at $p=-r^2\sigma^2/2$. This is not the case,
because Eqs.~\eqref{ps1} are even functions of the square root: changing its
sign leaves $P_s(p|x_0)$ unchanged. The only singularities are therefore poles. To find the poles we rewrite the denominator of Eqs.~\eqref{ps1} by defining $\sqrt{2p+r^2\sigma^2}=\sigma q$. Then, 
the denominator becomes $(\sigma^2/2)a^{2q}f(q)$, with
\begin{equation}
f(q)=(q+r)^2e^{2qL}-(q-r)^2,\qquad L=\ln(b/a).
\label{eq:app_f}
\end{equation}
Dividing numerator and denominator by $(\sigma^2/2)a^{2q}$,
Eqs.~\eqref{ps1} take the form $P_s(p|x_0)=G(q|x_0)/f(q)$, plus a constant
term $1$ for $x_0\leq a$, with
\begin{equation}
G(q|x_0)=\begin{cases}
-(q^2-r^2)\left(\dfrac{x_0}{a}\right)^{2r}\left(e^{2qL}-1\right), & x_0\leq a,\\[10pt]
2r\left(\dfrac{x_0}{a}\right)^{r}\left[(q+r)e^{q(L+u)}+(q-r)e^{q(L-u)}\right], & a\leq x_0\leq b,\\[10pt]
4rq\left(\dfrac{b}{a}\right)^{r}e^{qL}, & x_0\geq b,
\end{cases}
\label{eq:app_G}
\end{equation}
where $u=\ln(b/x_0)$. The constant term has no poles: it only produces the
singular contribution proportional to $\delta(T_{ab})$ and does not affect the
tail. The poles of $P_s(p|x_0)$ are the zeros of $f(q)$, i.e., the solutions of
\begin{equation}
e^{qL}=\pm\,\frac{q-r}{q+r} .
\label{eq:app_pole}
\end{equation}

For $p>-r^2\sigma^2/2$, $q$ is real and positive. Since $f(q)>0$, there are no poles in this region; at $q=0$ both
$f$ and $G$ vanish and the singularity cancels, as expected from the parity of
$P_s$ in $q$. The poles therefore lie at $p<-r^2\sigma^2/2$, where $q$ is imaginary. Then we can write $q=i\gamma$ 
with $\gamma>0$. Now, we have to find $\gamma$ from Eq.~\eqref{eq:app_pole}. Writing
$r+i\gamma=|r+i\gamma|\,e^{i\theta}$, with $\theta=\arctan(\gamma/r)$, we have
$(i\gamma-r)/(i\gamma+r)=-e^{-2i\theta}$, and Eq.~\eqref{eq:app_pole} reads
$e^{i\gamma L}=\mp e^{-2i\theta}$. The upper sign gives $\gamma L=\pi-2\theta$,
i.e., $\tan(\gamma L/2)=\cot\theta=r/\gamma$, or
\begin{equation}
\gamma\tan\left(\frac{\gamma L}{2}\right)=r ,
\label{eq:app_gamma}
\end{equation}
which has exactly one root $\gamma_c$ in $(0,\pi/L)$, since the left-hand side
increases monotonically from $0$ to $\infty$ in this interval. The lower sign
gives $\tan(\gamma L/2)=-\gamma/r$, whose roots satisfy $\gamma>\pi/L$. Since
$p=\sigma^2(q^2-r^2)/2=-\sigma^2(\gamma^2+r^2)/2$, the pole closest to the
origin is located at $p=-k_c$, with
\begin{equation*}
k_c=\frac{\sigma^2}{2}\left(r^2+\gamma_c^2\right),
\end{equation*}
which is Eq.~\eqref{eq:tail_kc}. The remaining poles, with larger values of
$\gamma$, give contributions that decay faster and provide the corrections to
Eq.~\eqref{eq:tail_kc}.

Next we compute the residue at the pole.
If $P_s=N(p)/D(p)$ and $D$ has a simple zero at $p_c$, the residue is
$N(p_c)/D'(p_c)$. Since $P_s=G(q)/f(q)$ and $dq/dp=1/(\sigma^2q)$, the chain
rule gives
\begin{equation}
A(x_0)=\frac{\sigma^2q_c\,G(q_c|x_0)}{f'(q_c)} ,\qquad q_c=i\gamma_c .
\label{eq:app_A}
\end{equation}
To simplify $f'(q_c)$, we use the pole condition~\eqref{eq:app_pole} with the
upper sign, $e^{q_cL}=(q_c-r)/(q_c+r)$, which yields
\begin{equation*}
f'(q_c)=2(q_c+r)e^{2q_cL}+2L(q_c+r)^2e^{2q_cL}-2(q_c-r)
=2(q_c-r)\left[L(q_c-r)-\frac{2r}{q_c+r}\right].
\end{equation*}
For $x_0\geq b$, Eq.~\eqref{eq:app_G} gives
$G(q_c)=4rq_c(b/a)^r(q_c-r)/(q_c+r)$, and Eq.~\eqref{eq:app_A} becomes
\begin{equation*}
A(x_0)=\frac{2r\sigma^2q_c^2\,(b/a)^r}{L(q_c^2-r^2)-2r}
=\frac{2r\sigma^2\gamma_c^2}{2r+L(\gamma_c^2+r^2)}\left(\frac{b}{a}\right)^r
=\kappa\left(\frac{b}{a}\right)^r,
\end{equation*}
where we used $q_c^2=-\gamma_c^2$. For $x_0\leq a$, the pole condition gives
$e^{2q_cL}-1=-4q_cr/(q_c+r)^2$, and the same steps lead to
$A(x_0)=\kappa(x_0/a)^{2r}$. For $a\leq x_0\leq b$, the bracket in
Eq.~\eqref{eq:app_G} becomes, at the pole,
$(q_c-r)[e^{q_cu}+e^{-q_cu}(q_c-r)/(q_c+r)]$, and with $q_c=i\gamma_c$ one finds
$A(x_0)=\kappa(x_0/a)^r[\cos(\gamma_c u)+(r/\gamma_c)\sin(\gamma_c u)]$. Using
$r/\gamma_c=\tan(\gamma_cL/2)$ from Eq.~\eqref{eq:app_gamma}, the bracket equals
$\cos[\gamma_c\ln(x_0/\sqrt{ab})]/\cos(\gamma_cL/2)$, and writing
$(x_0/a)^r=(b/a)^{r/2}(x_0/\sqrt{ab})^r$ one obtains Eq.~\eqref{eq:A_x0} for
$r>0$. For $r<0$, the same calculation applied to Eq.~\eqref{ps2} gives the
same results with $r$ replaced by $|r|$ and $x_0$ by $ab/x_0$, which completes
Eq.~\eqref{eq:A_x0}.

\section{Integrability of observables for $r\neq 0$}
\label{app:integrability}
In this appendix we derive the integrability conditions, Eqs.~\eqref{C1} and \eqref{C2}. To compute $\rho(x|x_0)$ let us write the propagator \eqref{eq:propagator} in the form
$$
P(x,t|x_{0})=\frac{(x_{0}/x)^{r}}{x\sqrt{2\pi\sigma^{2}}}\frac{1}{\sqrt{t}}\exp\left[-\frac{1}{2\sigma^{2}t}\ln^{2}(x/x_{0})-\frac{r^{2}\sigma^{2}}{2}t\right].
$$
To perform the integration over time we make use of $\int_0^\infty t^{-1/2}e^{-A/t-Bt}\,dt=\sqrt{\pi/B}\,e^{-2\sqrt{AB}}$ taking care that $r$ and $\ln(x/x_0)$ may be positive or negative. Then,
$$
\rho(x|x_{0})=\frac{(x_{0}/x)^{r}}{x\sigma^{2}}\frac{1}{\sqrt{r^{2}}}\exp\left[-\sqrt{r^{2}\ln^{2}(x/x_{0})}\right]. 
$$
Finally,
\begin{equation}
\rho(x|x_0)\underset{r>0}{=}\begin{cases}
\frac{1}{r\sigma^{2}x}, & x<x_{0},\\[2pt]
\frac{x_{0}^{2r}}{r\sigma^{2}x^{1+2r}}, & x>x_{0},
\end{cases}
\label{eq:rhomas}
\end{equation}
and
\begin{equation}
\rho(x|x_{0})\underset{r<0}{=}\begin{cases}
\frac{x^{2|r|-1}}{|r|\sigma^{2}x_{0}^{2|r|}}, & x<x_{0},\\[2pt]
\frac{1}{|r|\sigma^{2}x}, & x>x_{0}.
\end{cases}
\label{eq:rhomen}
\end{equation}
Inserting Eqs.~\eqref{eq:rhomas} and \eqref{eq:rhomen} into Eq.~\eqref{Zinf2}
one finds that $\langle Z_\infty\rangle$
is finite if and only if
\begin{equation*}
\int_0^{c}\mathcal{O}[x]\,\frac{dx}{x}<\infty\quad(r>0),\qquad
\int_c^\infty \mathcal{O}[x]\,\frac{dx}{x}<\infty\quad(r<0),
\end{equation*}
and
\begin{equation*}
\int_c^\infty \mathcal{O}[x]\,x^{-2r}\,\frac{dx}{x}<\infty\quad(r>0),\qquad
\int_0^{c}\mathcal{O}[x]\,x^{2|r|}\,\frac{dx}{x}<\infty\quad(r<0),
\end{equation*}
 for any $c>0$. These equations correspond to Eqs. \eqref{C1} and \eqref{C2}.

\bibliography{main}

@article{Kac49,
	author = {M. Kac},
	doi = {10.1090/s0002-9947-1949-0027960-x},
	journal = {Transactions of the American Mathematical Society},
	number = {1},
	pages = {1--13},
	publisher = {American Mathematical Society ({AMS})},
	title = {On distributions of certain Wiener functionals},
	url = {https://doi.org/10.1090%2Fs0002-9947-1949-0027960-x},
	volume = {65},
	year = 1949}

@article{bel2005weak,
  title={Weak ergodicity breaking in the continuous-time random walk},
  author={Bel, Golan and Barkai, Eli},
  journal={Physical Review Letters},
  volume={94},
  number={24},
  pages={240602},
  year={2005},
  publisher={APS}
}

@INPROCEEDINGS{Kac51,
       author = {{Kac}, M.},
        title = "{On Some Connections between Probability Theory and Differential and Integral Equations}",
    booktitle = {Second Berkeley Symposium on Mathematical Statistics and Probability},
         year = 1951,
       editor = {{Neyman}, Jerzy},
        month = jan,
        pages = {189-215},
       adsurl = {https://ui.adsabs.harvard.edu/abs/1951bsms.conf..189K}
}

@article{BaFlMe23,
  title = {Ergodic properties of Brownian motion under stochastic resetting},
  author = {Barkai, E. and Flaquer-Galm\'es, R. and M\'endez, V.},
  journal = {Physical Review E},
  volume = {108},
  issue = {6},
  pages = {064102},
  numpages = {20},
  year = {2023},
  month = {Dec},
  publisher = {American Physical Society},
  doi = {10.1103/PhysRevE.108.064102},
  url = {https://link.aps.org/doi/10.1103/PhysRevE.108.064102}
}

@article{De18,
  title = {Feynman-Kac equation revisited},
  author = {Wang, Xudong and Chen, Yao and Deng, Weihua},
  journal = {Physical Review E},
  volume = {98},
  issue = {5},
  pages = {052114},
  numpages = {13},
  year = {2018},
  month = {Nov},
  publisher = {American Physical Society},
  doi = {10.1103/PhysRevE.98.052114},
  url = {https://link.aps.org/doi/10.1103/PhysRevE.98.052114}
}

@article{LeBa19,
  title = {Infinite ergodic theory for heterogeneous diffusion processes},
  author = {Leibovich, N. and Barkai, E.},
  journal = {Physical Review E},
  volume = {99},
  issue = {4},
  pages = {042138},
  numpages = {15},
  year = {2019},
  month = {Apr},
  publisher = {American Physical Society},
  doi = {10.1103/PhysRevE.99.042138},
  url = {https://link.aps.org/doi/10.1103/PhysRevE.99.042138}
}

@article{PS22,
  title = {Extreme value statistics and arcsine laws for heterogeneous diffusion processes},
  author = {Singh, Prashant},
  journal = {Physical Review E},
  volume = {105},
  issue = {2},
  pages = {024113},
  numpages = {12},
  year = {2022},
  month = {Feb},
  publisher = {American Physical Society},
  doi = {10.1103/PhysRevE.105.024113},
  url = {https://link.aps.org/doi/10.1103/PhysRevE.105.024113}
}

@article{WeBa09,
  title = {Ergodic properties of fractional Brownian-Langevin motion},
  author = {Deng, Weihua and Barkai, Eli},
  journal = {Physical Review E},
  volume = {79},
  issue = {1},
  pages = {011112},
  numpages = {7},
  year = {2009},
  month = {Jan},
  publisher = {American Physical Society},
  doi = {10.1103/PhysRevE.79.011112},
  url = {https://link.aps.org/doi/10.1103/PhysRevE.79.011112}
}

@article{He08,
  title = {Random Time-Scale Invariant Diffusion and Transport Coefficients},
  author = {He, Y. and Burov, S. and Metzler, R. and Barkai, E.},
  journal = {Physical Review Letters},
  volume = {101},
  issue = {5},
  pages = {058101},
  numpages = {4},
  year = {2008},
  month = {Jul},
  publisher = {American Physical Society},
  doi = {10.1103/PhysRevLett.101.058101},
  url = {https://link.aps.org/doi/10.1103/PhysRevLett.101.058101}
}

@article{Th14,
  title = {Weak ergodicity breaking in an anomalous diffusion process of mixed origins},
  author = {Thiel, Felix and Sokolov, Igor M.},
  journal = {Physical Review E},
  volume = {89},
  issue = {1},
  pages = {012136},
  numpages = {7},
  year = {2014},
  month = {Jan},
  publisher = {American Physical Society},
  doi = {10.1103/PhysRevE.89.012136},
  url = {https://link.aps.org/doi/10.1103/PhysRevE.89.012136}
}

@article{Me15,
title = {A toolbox for determining subdiffusive mechanisms},
journal = {Physics Reports},
volume = {573},
pages = {1-29},
year = {2015},
issn = {0370-1573},
doi = {https://doi.org/10.1016/j.physrep.2015.01.002},
url = {https://www.sciencedirect.com/science/article/pii/S0370157315001404},
author = {Yasmine Meroz and Igor M. Sokolov}
}

@article{Bu10,
	author = {S. Burov and R. Metzler and E. Barkai},
	doi = {10.1073/pnas.1003693107},
	journal = {Proceedings of the National Academy of Sciences},
	number = {30},
	pages = {13228-13233},
	title = {Aging and nonergodicity beyond the Khinchin theorem},
	volume = {107},
	year = {2010}}

@article{Darling_1957,
    title={On occupation times for Markoff processes},
    year={1957},
    author={D. A. Darling and Mark Kac},
    doi={10.1090/s0002-9947-1957-0084222-7},
    mag_id={2008594757},
    journal={Transactions of the American Mathematical Society},
    volume={84},
    pages={444-458}
}

@article{BlackScholes73,
  author  = {Black, Fischer and Scholes, Myron},
  title   = {The Pricing of Options and Corporate Liabilities},
  journal = {Journal of Political Economy},
  volume  = {81},
  number  = {3},
  pages   = {637--654},
  year    = {1973},
  doi     = {10.1086/260062}
}

@book{May73,
  author    = {May, Robert M.},
  title     = {Stability and Complexity in Model Ecosystems},
  publisher = {Princeton University Press},
  address   = {Princeton, NJ},
  year      = {1973}
}

@article{Marchetti13,
  author  = {Marchetti, M. C. and Joanny, J. F. and Ramaswamy, S. and Liverpool, T. B. and Prost, J. and Rao, M. and Simha, R. Aditi},
  title   = {Hydrodynamics of soft active matter},
  journal = {Reviews of Modern Physics},
  volume  = {85},
  number  = {3},
  pages   = {1143--1189},
  year    = {2013},
  doi     = {10.1103/RevModPhys.85.1143}
}

@article{Bouchaud00,
  author  = {Bouchaud, Jean-Philippe and M{\'e}zard, Marc},
  title   = {Wealth condensation in a simple model of economy},
  journal = {Physica A: Statistical Mechanics and its Applications},
  volume  = {282},
  number  = {3-4},
  pages   = {536--545},
  year    = {2000},
  doi     = {10.1016/S0378-4371(00)00205-3}
}

@article{BouchaudGeorges90,
  author  = {Bouchaud, Jean-Philippe and Georges, Antoine},
  title   = {Anomalous diffusion in disordered media: statistical mechanisms, models and physical applications},
  journal = {Physics Reports},
  volume  = {195},
  number  = {4-5},
  pages   = {127--293},
  year    = {1990},
  doi     = {10.1016/0370-1573(90)90099-N}
}

@article{Majumdar05,
  author  = {Majumdar, Satya N.},
  title   = {Brownian Functionals in Physics and Computer Science},
  journal = {Current Science},
  volume  = {89},
  number  = {12},
  pages   = {2076--2092},
  year    = {2005}
}

@article{Grebenkov07,
  author  = {Grebenkov, Denis S.},
  title   = {Residence times and other functionals of stopped diffusions},
  journal = {Physical Review E},
  volume  = {76},
  number  = {4},
  pages   = {041139},
  year    = {2007},
  doi     = {10.1103/PhysRevE.76.041139}
}

@article{Levy39,
  author  = {L{\'e}vy, Paul},
  title   = {Sur certains processus stochastiques homog{\`e}nes},
  journal = {Compositio Mathematica},
  volume  = {7},
  pages   = {283--339},
  year    = {1939}
}

@article{Giordano2023,
  author  = {Giordano, Stefano and Cleri, Fabrizio and Blossey, Ralf},
  title   = {Infinite ergodicity in generalized geometric {B}rownian motions with nonlinear drift},
  journal = {Phys. Rev. E},
  volume  = {107},
  pages   = {044111},
  year    = {2023},
  doi     = {10.1103/PhysRevE.107.044111}
}

@article{Imhof1986,
  author  = {Imhof, J.-P.},
  title   = {On the time spent above a level by {B}rownian motion with negative drift},
  journal = {Adv. Appl. Probab.},
  volume  = {18},
  pages   = {1017--1018},
  year    = {1986},
  doi     = {10.2307/1427261}
}

@article{DoneyGrey1989,
  author  = {Doney, R. A. and Grey, D. R.},
  title   = {Some remarks on {B}rownian motion with drift},
  journal = {J. Appl. Probab.},
  volume  = {26},
  pages   = {659--663},
  year    = {1989},
  doi     = {10.2307/3214425}
}

@article{Akahori1995,
  author  = {Akahori, Jir{\^o}},
  title   = {Some formulae for a new type of path-dependent option},
  journal = {Ann. Appl. Probab.},
  volume  = {5},
  pages   = {383--388},
  year    = {1995}
}

@article{Dassios1995,
  author  = {Dassios, Angelos},
  title   = {The distribution of the quantile of a {B}rownian motion with drift and the pricing of related path-dependent options},
  journal = {Ann. Appl. Probab.},
  volume  = {5},
  pages   = {389--398},
  year    = {1995}
}

@article{Takacs1996,
  author  = {Tak{\'a}cs, Lajos},
  title   = {On a generalization of the arc-sine law},
  journal = {Ann. Appl. Probab.},
  volume  = {6},
  pages   = {1035--1040},
  year    = {1996},
  doi     = {10.1214/aoap/1034968240}
}

@article{Pechtl1999,
  author  = {Pechtl, Andreas},
  title   = {Distributions of occupation times of {B}rownian motion with drift},
  journal = {J. Appl. Math. Decis. Sci.},
  volume  = {3},
  pages   = {41--62},
  year    = {1999}
}

@article{Linetsky1999,
  author  = {Linetsky, Vadim},
  title   = {Step options},
  journal = {Math. Finance},
  volume  = {9},
  pages   = {55--96},
  year    = {1999},
  doi     = {10.1111/1467-9965.00063}
}

@article{Hugonnier1999,
  author  = {Hugonnier, Julien-N.},
  title   = {The {F}eynman--{K}ac formula and pricing occupation time derivatives},
  journal = {Int. J. Theor. Appl. Finance},
  volume  = {2},
  pages   = {153--178},
  year    = {1999},
  doi     = {10.1142/S021902499900011X}
}

@article{Fusai2000,
  author  = {Fusai, Gianluca},
  title   = {Corridor options and arc-sine law},
  journal = {Ann. Appl. Probab.},
  volume  = {10},
  pages   = {634--663},
  year    = {2000},
  doi     = {10.1214/aoap/1019487359}
}

@book{BorodinSalminen2002,
  author    = {Borodin, Andrei N. and Salminen, Paavo},
  title     = {Handbook of {B}rownian Motion---Facts and Formulae},
  edition   = {2nd},
  publisher = {Birkh{\"a}user},
  address   = {Basel},
  year      = {2002}
}

@article{PetersKlein2013,
  author  = {Peters, Ole and Klein, William},
  title   = {Ergodicity breaking in geometric {B}rownian motion},
  journal = {Phys. Rev. Lett.},
  volume  = {110},
  pages   = {100603},
  year    = {2013},
  doi     = {10.1103/PhysRevLett.110.100603}
}

@article{Peters2019,
  author  = {Peters, Ole},
  title   = {The ergodicity problem in economics},
  journal = {Nat. Phys.},
  volume  = {15},
  pages   = {1216--1221},
  year    = {2019},
  doi     = {10.1038/s41567-019-0732-0}
}

@article{Stojkoski2021,
  author  = {Stojkoski, Viktor and Sandev, Trifce and Kocarev, Ljupco and Pal, Arnab},
  title   = {Geometric {B}rownian motion under stochastic resetting: {A} stationary yet nonergodic process},
  journal = {Phys. Rev. E},
  volume  = {104},
  pages   = {014121},
  year    = {2021},
  doi     = {10.1103/PhysRevE.104.014121}
}

@article{Cherstvy2021,
  author  = {Cherstvy, Andrey G. and Vinod, Deepak and Aghion, Erez and Sokolov, Igor M. and Metzler, Ralf},
  title   = {Scaled geometric {B}rownian motion features sub- or superexponential ensemble-averaged, but linear time-averaged mean-squared displacements},
  journal = {Phys. Rev. E},
  volume  = {103},
  pages   = {062127},
  year    = {2021},
  doi     = {10.1103/PhysRevE.103.062127}
}

@article{Vinod2022,
  author  = {Vinod, Deepak and Cherstvy, Andrey G. and Wang, Wei and Metzler, Ralf and Sokolov, Igor M.},
  title   = {Nonergodicity of reset geometric {B}rownian motion},
  journal = {Phys. Rev. E},
  volume  = {105},
  pages   = {L012106},
  year    = {2022},
  doi     = {10.1103/PhysRevE.105.L012106}
}

@article{CaiChenWan2010,
  author  = {Cai, Ning and Chen, Nan and Wan, Xiangwei},
  title   = {Occupation times of jump-diffusion processes with double exponential jumps and the pricing of options},
  journal = {Math. Oper. Res.}, volume = {35}, pages = {412--437}, year = {2010},
  doi     = {10.1287/moor.1100.0447}
}

@book{Borodin2017,
  author = {Borodin, Andrei N.}, title = {Stochastic Processes},
  series = {Probability and Its Applications}, publisher = {Birkh{\"a}user},
  address = {Cham}, year = {2017}, doi = {10.1007/978-3-319-62310-8}
}

@article{Barkai2006,
  author = {Barkai, E.},
  title = {Residence time statistics for normal and fractional diffusion in a force field},
  journal = {J. Stat. Phys.}, volume = {123}, pages = {883--907}, year = {2006},
  doi = {10.1007/s10955-006-9109-8}
}

@book{Pru,
  author    = {Prudnikov, A. P. and Brychkov, Yu. A. and Marichev, O. I.},
  title     = {Integrals and Series, Vol.~5: Inverse {L}aplace Transforms},
  publisher = {Gordon and Breach},
  address   = {New York},
  year      = {1992}
}

\end{document}